\documentclass{article} 
\usepackage{iclr2027_conference,times}

\usepackage{amsmath,amsfonts,bm}

\def\eqref#1{equation~\ref{#1}}

\def\1{\bm{1}}

\DeclareMathAlphabet{\mathsfit}{\encodingdefault}{\sfdefault}{m}{sl}
\SetMathAlphabet{\mathsfit}{bold}{\encodingdefault}{\sfdefault}{bx}{n}

\newcommand{\R}{\mathbb{R}}

\usepackage{hyperref}
\usepackage{url}
\usepackage{float}

\usepackage{booktabs}       
\usepackage{amsfonts}       
\usepackage{nicefrac}       
\usepackage{microtype}      
\usepackage[table]{xcolor}  

\usepackage{amsmath,amssymb}
\usepackage{graphicx}
\usepackage{multirow}
\usepackage{makecell}       
\usepackage{subcaption}
\usepackage{siunitx}
\usepackage{xspace}
\usepackage{enumitem}

\newcommand{\benchmark}{NEST\xspace}
\newcommand{\model}{NESTOR\xspace}
\newcommand{\ie}{\textit{i.e.}}
\newcommand{\eg}{\textit{e.g.}}

\title{NEST: A Large-Scale Benchmark for\\Predicting fMRI in Native Anatomy from\\EEG and Structural MRI}

\iclrfinalcopy 

\author{
Thomas Cong$^1$ \qquad Xinkai Yu$^2$ \qquad Konstantinos Kontras$^{1,3}$ \qquad Wei Dai$^1$
\\
\textbf{ Maarten De Vos$^3$ \qquad Paul Pu Liang$^1$ \qquad Ila Fiete$^1$ \qquad Jaedong Hwang$^1$}
\\
$^1$Massachusetts Institute of Technology \quad
$^2$University of Pennsylvania \quad
$^3$KU Leuven
}

\begin{document}

\maketitle

\begin{abstract}

Predicting functional MRI (fMRI) from non-invasive electrophysiology (EEG) could enable cost-effective, high-resolution brain imaging, yet existing benchmarks omit subject-specific anatomies and rely on small cohorts that include fewer than $40$ subjects.
We propose NEST (\textbf{N}ative-anatomy \textbf{E}EG--\textbf{s}MRI--fMRI \textbf{T}ri-modal benchmark), a large-scale benchmark for predicting 4D fMRI in native anatomy from EEG and structural MRI during naturalistic viewing.
By aligning separately recorded EEG and fMRI through a shared film timeline, rather than requiring simultaneous recording, NEST scales to $904$ and $963$ subjects watching two films, over $30\times$ more subjects than any dataset used in prior EEG-to-fMRI benchmarks.
Models are evaluated on unseen subjects by voxel-level reconstruction, regional temporal correlation, and functional connectivity.
We also propose NESTOR, which uses modality-specific conditioning, in which the subject's sMRI serves as a static anatomical condition and the EEG as a time-varying condition.
NESTOR outperforms existing EEG-to-fMRI models by a clear margin, highlighting the importance of the subject's native anatomy.
We demonstrate that NESTOR transfers to unseen movies in a zero-shot setting, indicating that it truly predicts fMRI from EEG signals rather than merely memorizing stimulus-specific fMRI patterns\footnote{\url{https://jd730.github.io/projects/NEST}}.
\end{abstract}


\begin{figure}[t]
  \centering
  \includegraphics[width=0.95\linewidth]{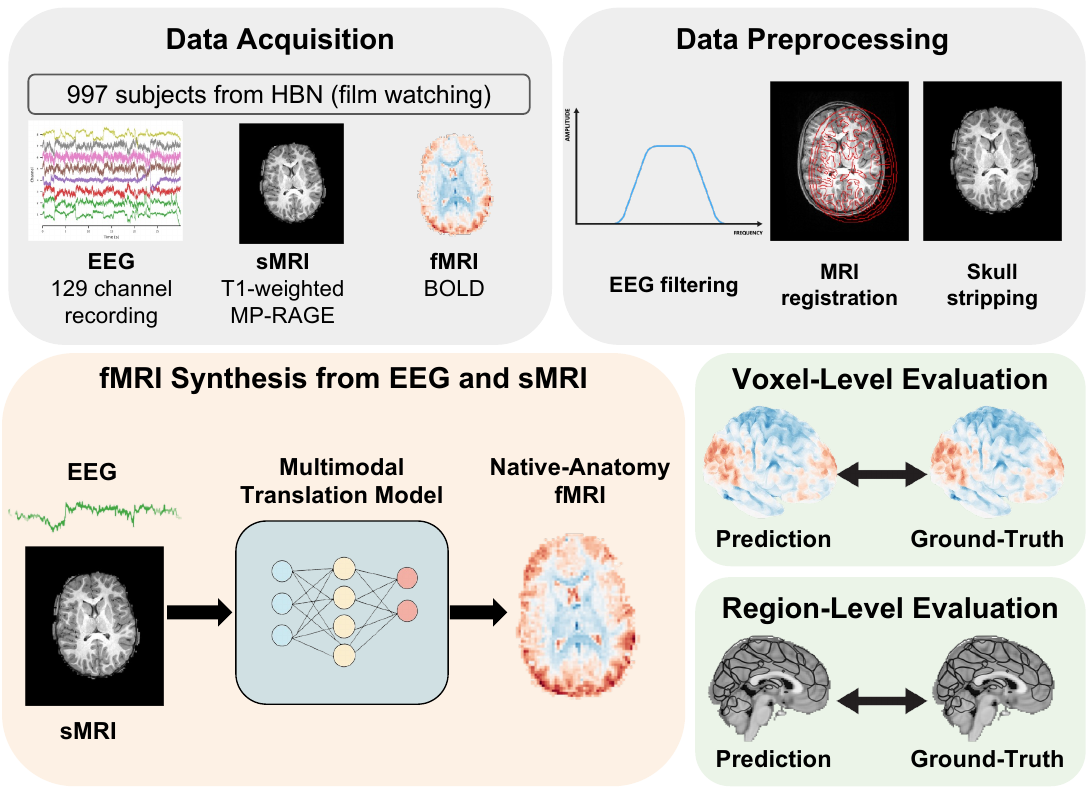}
  \caption{\textbf{Overview of \benchmark.}
    \benchmark provides matched (EEG, sMRI, fMRI) triplets from $904$ and $963$ subjects for two films (\emph{Despicable Me} and \emph{The Present}) in the Healthy Brain Network~\citep{alexander2017open}, supporting the prediction of naturalistic-viewing brain dynamics in native anatomy.
    \textbf{(a) Data Acquisition.} Each subject contributes $129$-channel EEG, a T1-weighted MP-RAGE structural MRI, and fMRI, with EEG and fMRI recorded in separate sessions while the subject watched the same films.
    \textbf{(b) Data Preprocessing.} A standardized pipeline filters the EEG and aligns the fMRI to the subject's own T1-weighted space with fMRIPrep~\citep{esteban2019fmriprep}, with no warping to a group template.
    \textbf{(c) fMRI Synthesis.} A multimodal model translates EEG and sMRI into fMRI.
    \textbf{(d) Evaluation.} Predictions are scored against the measured fMRI at the voxel level (masked MSE, PSNR) and at the ROI level by temporal correlation and functional connectivity.
  }
  \label{fig:overview}
\end{figure}

\section{Introduction}
\label{sec:intro}

Functional MRI (fMRI) is the dominant tool for whole-brain functional imaging, but it is expensive, motion-sensitive, and confined to the scanner~\citep{glover2011overview,poldrack2017scanning}.
Conversely, electroencephalography (EEG) is portable and inexpensive but under-samples the brain, with only $64$--$256$ scalp channels and limited spatial resolution~\citep{michel2019eeg}.
The two modalities are complementary, since EEG offers portability and millisecond timing while fMRI offers whole-brain coverage and spatial localization.
Cross-modal translation from EEG to fMRI~\citep{calhas2023eeg,li2024neurobolt,li2026unebolt,li2026mind,ma2025deep,yao2025catd} aims to overcome this divide by synthesizing whole-brain functional maps directly from portable recordings.
Existing methods, however, take no structural MRI as input, so none of them see the anatomy of the subject whose brain they predict.
Meanwhile, stimulus-conditioned fMRI encoders~\citep{cichy2019algonauts,gifford2023algonauts,d'ascoli2026tribe} address an orthogonal task, predicting fMRI from the external stimulus itself rather than from the subject's actual neural response.

Existing EEG-to-fMRI works predict BOLD signals in predefined regions of interest (ROIs) of a group atlas~\citep{li2024neurobolt,li2026unebolt,li2026mind} or on a template cortical surface~\citep{yao2025catd}.
Both formulations discard individual anatomy by construction. 
Consequently, they are poorly suited for analyses conducted in native space, such as presurgical~\citep{bookheimer2007presurgical} or precision functional mapping~\citep{gordon2017precision}.
This limitation is especially acute in lesioned or atrophic brains, where template normalization is least reliable~\citep{brett2001spatial}.
The other line predicts whole-brain volumes in each scan's native space from EEG alone~\citep{calhas2023eeg,lanzino2024nt,he2025spec2vol,roos2025e2fnet}, so a model must infer the subject's anatomy from a signal that carries little of it and can at best reproduce an average brain.
Because static anatomy dominates voxel intensities, such a prediction can score well on voxel metrics without tracking the BOLD time course.
Both lines also depend on simultaneous EEG--fMRI recordings, which are difficult to acquire at scale~\citep{li2026mind}, so their cohorts span only tens of subjects, limiting both the training data and the number of unseen subjects available for testing.

To ground prediction in each subject's own anatomy and to train on hundreds of subjects while testing on dozens of unseen ones, we introduce \textbf{\benchmark} (\textbf{N}ative-anatomy \textbf{E}EG--\textbf{s}MRI--fMRI \textbf{T}ri-modal benchmark), a benchmark for predicting 4D fMRI in native anatomy from EEG and structural MRI (sMRI) (see Figure~\ref{fig:overview}).
\benchmark comprises two per-film cohorts of $904$ (\emph{Despicable Me}) and $963$ (\emph{The Present}) subjects from the Healthy Brain Network~\citep{alexander2017open}, each with $129$-channel EEG, T1-weighted sMRI, and film-watching fMRI, partitioned into subject-disjoint train/val/test splits and released entirely in each subject's native anatomical space.
Because EEG and fMRI are collected in separate visits, the two modalities are aligned based on the shared movie timeline rather than simultaneous
recording.
Finally, our evaluation protocol scores models on held-out subjects by voxel-level reconstruction, and region-level temporal correlation and functional connectivity.

We also propose \textbf{\model} that maps a subject's EEG and structural MRI to fMRI. To our knowledge, \model represents the first framework to achieve this cross-modal synthesis. Given a subject's structural MRI and EEG, \model predicts fMRI by combining the anatomical features supplied by MRI, and the activity fluctuation and localization provided by EEG using spatial and temporal bases.
In within-film evaluation, \model achieved the best score on all six metrics on both films. When trained on the other film, \model still exceeded every target-trained baseline on five of six metrics for \emph{Despicable Me} and four of six for \emph{The Present.}
The contribution of this paper is summarized as follows:
\begin{itemize}
    \item We introduce the task of predicting $4$D fMRI from EEG and the subject's structural MRI.
      This formulation keeps predictions in the subject's native anatomy rather than on a group template and avoids inferring that anatomy from EEG alone.
    \item We build \benchmark from the public Healthy Brain Network release by aligning separately recorded EEG and fMRI through a shared film, which yields over $30\times$ more subjects than any dataset used in prior EEG-to-fMRI benchmarks.
    \item  We propose \model, which uses modality-specific conditioning, with the subject's sMRI supplying the anatomy of every predicted volume and the EEG driving how the volumes change over time.
    \model outperforms existing EEG-to-fMRI models on nearly all metrics and transfers zero-shot to the other film.
\end{itemize}

\section{Related Work}
\label{sec:related}

EEG-to-fMRI translation has moved from linear to deep models while remaining limited by the scarcity of simultaneous EEG--fMRI data~\citep{li2026mind}.
Early work relates EEG to fMRI in cohorts of at most $20$ subjects~\citep{deligianni2014relating,meir2014eeg,walz2015prestimulus,pereira2020disentangling}.
NeuroBOLT~\citep{li2024neurobolt} and UnEBOLT~\citep{li2026unebolt} predict ROI values across subjects from the $16$\,s of EEG preceding each frame, on $22$ resting-state and $10$ auditory-task subjects.
CATD~\citep{yao2025catd} generates cortical-surface fMRI with an EEG-conditioned diffusion model, and UniEFS~\citep{li2026mind} unifies region-specific models into one full-brain ROI-level model with an HCP-pretrained fMRI decoder and context tokens for age, sex, and vigilance, trained on $33$ simultaneously recorded subjects.
Whole-volume methods instead predict volumetric fMRI from EEG using encoder--decoder architectures.
NT-ViT~\citep{lanzino2024nt} uses a Vision Transformer~\citep{dosovitskiy2021an} with a domain-matching module that aligns EEG and fMRI representations during training.
Spec2VolCAMU-Net~\citep{he2025spec2vol} pairs a multi-directional time--frequency convolutional attention encoder with a Vision-Mamba U-Net decoder.
E2fNet~\citep{roos2025e2fnet} is evaluated on the three datasets assembled by \citet{calhas2023eeg}, whose largest cohort has $20$ subjects.
Three limits are common to these studies (see Table~\ref{tab:dataset_comparison}).
Cohorts stay at tens of subjects, EEG montages have at most $64$ channels, and most work is in MNI152 space.
The first two follow from the cost of simultaneous acquisition~\citep{li2026mind}.
The third follows from standard preprocessing, which normalizes subjects to a template for group statistics~\citep{esteban2019fmriprep} and discards the morphology on which presurgical and precision functional mapping operate~\citep{brett2001spatial,gordon2017precision}.
\benchmark instead pairs EEG and fMRI from separate sessions of the same subject through a shared film, which yields $904$ subjects for \emph{Despicable Me} and $963$ for \emph{The Present}, with $129$-channel EEG and voxel-level fMRI targets in each subject's native anatomy, at the cost of EEG--fMRI simultaneity (see Section~\ref{subsec:task}).

\begin{table}[t!]
\centering
\small
\caption{Comparison with existing EEG-to-fMRI benchmarks.
Prior benchmarks predict either regions of a group atlas or volumes on each scan's raw grid, from EEG alone and tens of simultaneously recorded subjects.
\benchmark is, to our knowledge, the first to give the model each subject's structural MRI and to predict volumes aligned to it, with over $900$ subjects per film.
 }
\vspace{-0.1cm}
\label{tab:dataset_comparison}
\setlength{\tabcolsep}{3pt}
\resizebox{0.9\linewidth}{!}{%
\begin{tabular}{llccc|ccc}
\toprule
Benchmark & Dataset  & Task  & \makecell{\#\\subjects} & EEG (\# ch.)& \makecell{Full\\Brain} & \makecell{Native\\Space} & \makecell{sMRI\\input} \\
\midrule
\multirow{3}{*}{\citet{calhas2023eeg}} & \citet{deligianni2014relating} & resting (eyes open) & 10 & 64 & $\checkmark$ & $\checkmark$ & $\times$\\
& \citet{walz2015prestimulus} & oddball & 10 & 43 & $\checkmark$ & $\checkmark$ & $\times$\\
& \citet{pereira2020disentangling} & decision making & 20 & 64 & $\checkmark$ & $\checkmark$ & $\times$ \\
\midrule
\multirow{2}{*}{\citet{li2024neurobolt}} & \multirow{2}{*}{\citet{li2024neurobolt}} & resting state & 22 & 32 (26 used) & $\times$ & $\times$ & $\times$ \\
& & auditory task & 10 & 32 (31 used) & $\times$ & $\times$ & $\times$ \\
\midrule
\multirow{2}{*}{\citet{li2026mind}} & \citet{li2024neurobolt} & resting state & 22 & 32 (23 used) & $\times$ & $\times$ & $\times$ \\
&\citet{li2026mind} & resting state & 11 & 32 (23 used) & $\times$ & $\times$ & $\times$ \\
\midrule
\multirow{2}{*}{\benchmark (ours)} & \citet{alexander2017open} & \emph{Despicable Me} & 904 & 129 & $\checkmark$ & $\checkmark$ & $\checkmark$ \\
& \citet{alexander2017open} & \emph{The Present} & 963 & 129 & $\checkmark$ & $\checkmark$ & $\checkmark$ \\
\bottomrule
\end{tabular}%
}
\end{table}

\section{\benchmark: A Benchmark for Predicting fMRI in Native Anatomy}
\label{sec:benchmark}

\benchmark is a large-scale benchmark for generating $4$D fMRI during naturalistic viewing from subject-paired electroencephalography (EEG) and structural MRI (sMRI).
We curate two per-film cohorts from the Child Mind Institute Healthy Brain Network (HBN)~\citep{alexander2017open}: $904$ subjects for \emph{Despicable Me} and $963$ subjects for \emph{The Present} (with $870$ subjects contributing both films and $997$ subjects contributing at least one), each contributing $129$-channel EEG, T1-weighted MP-RAGE sMRI, and film-watching fMRI, partitioned subject-disjointly into $787/40/77$ and $841/40/82$ train/val/test splits.
Table~\ref{tab:dataset_comparison} shows \benchmark's advantages over prior EEG--fMRI corpora, being over $30\times$ larger by subject count, and on a $129$-channel montage rather than $64$ or fewer.
Unlike existing benchmarks, \benchmark is not simultaneously acquired.
Rather, EEG and fMRI come from separate sessions of the same subject and are aligned in movie time through the shared films.

\subsection{Task Formulation}
\label{subsec:task}

Let $\mathbf{x}^{\text{eeg}} \in \R^{C \times T_e}$ denote a segment of the subject's EEG with $C$ electrodes sampled at $f_s$\,Hz over $T_e$ samples, recorded while the subject watched a segment of a film, and let $\mathbf{x}^{\text{sMRI}} \in \R^{H \times W \times D}$ denote the subject's T1-weighted structural scan in its native space.
The benchmark asks a model to predict the subject's fMRI over the same segment of the film,
\begin{equation}
\hat{\mathbf{y}}
\;=\; g_\theta\!\bigl(\mathbf{x}^{\text{eeg}},\, \mathbf{x}^{\text{sMRI}}\bigr)
\;\in\; \R^{H \times W \times D \times T_f},
\label{eq:task}
\end{equation}
where $g_\theta$ is the translation model under evaluation, $T_f \ll T_e$ reflects the lower temporal resolution of fMRI, and the output grid matches the native spatial dimensions of $\mathbf{x}^{\text{sMRI}}$.
The target $\mathbf{y}$ is the subject's measured fMRI over the corresponding segment, recorded in a separate session and aligned to the EEG via shared movie timestamps (see Section~\ref{subsec:data}).
Consequently, only stimulus-driven functional activity is predictable from the EEG.
Session-specific spontaneous fluctuations are uncorrelated across visits and constitute irreducible target variance.
Because evaluation is conducted on unseen test subjects, $g_\theta$ must generalize across individuals.
Providing $\mathbf{x}^{\text{sMRI}}$ as structural input relieves the model from inferring cortical anatomy from scalp voltages, focusing the task on mapping functional dynamics onto a known structural substrate.

\begin{figure}[t!]
  \centering
  \includegraphics[width=0.8\linewidth]{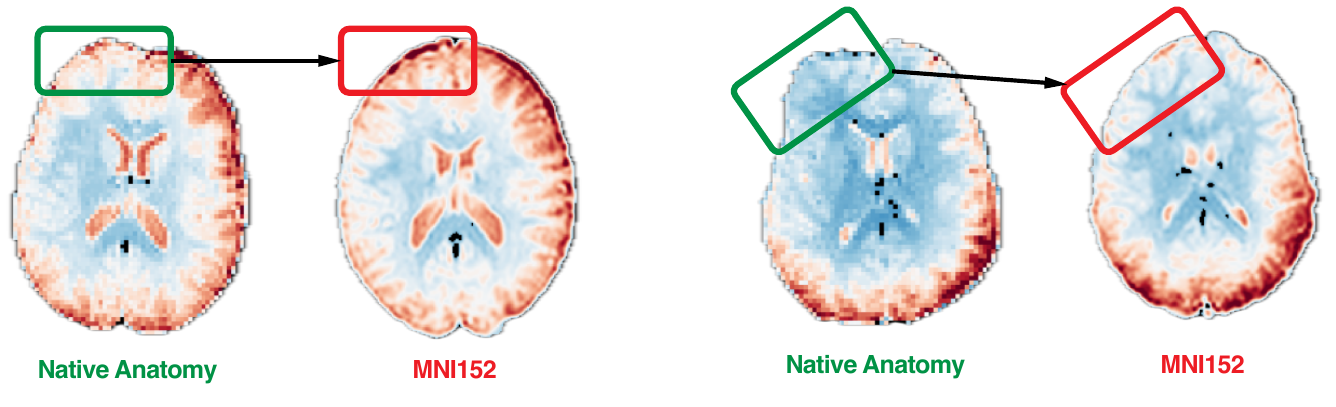}
  \caption{\textbf{Warping to a group template distorts each subject's anatomy.}
  Each pair shows one subject in its native space (left) and after MNI152 normalization (right), and the two subjects are shown at different axial levels.
  The green and red boxes mark the same anatomical region in the two coordinate systems, and the arrow shows how normalization displaces and reshapes it.
  Panels are cropped and scaled separately, so compare within a pair.
  \benchmark is released without this normalization.}
  \label{fig:template_problem}
\end{figure}

\subsection{Subject-Native Anatomy}
\label{subsec:native}

\benchmark provides the sMRI, the fMRI, and the brain masks in each subject's native space, without warping to a group template such as MNI152.
As illustrated across representative subjects in Figure~\ref{fig:template_problem}, retaining native space preserves fine-grained cortical folding and individual morphological variation that are routinely smoothed out by template normalization.
Consequently, our evaluation suite evaluates predictions directly against subject-native references, allowing trained models to generalize to unseen subjects without requiring template warping.

\subsection{Data}
\label{subsec:data}

We build \benchmark from the HBN (Healthy Brain Network) MRI/EEG release\footnote{\url{https://fcon_1000.projects.nitrc.org/indi/cmi_healthy_brain_network}}~\citep{alexander2017open}, a transdiagnostic pediatric cohort acquired at four sites (with three contributing to NEST) with $129$-channel EGI EEG at $500$\,Hz, T1-weighted MP-RAGE at $0.8$\,mm, and multiband fMRI at $2.4$\,mm with temporal resolution $0.8$\,s.
We use the two naturalistic-viewing tasks available in both modalities, aligning fMRI and EEG to the movie timestamps for a clip of \emph{Despicable Me} ($10.0$\,min fMRI vs.\ $2.9$\,min EEG) and the short film \emph{The Present} ($3.3$\,min vs.\ $3.4$\,min).
A subject enters a per-film cohort if the release contains a usable T1 together with that film's EEG and fMRI (see Table~\ref{tab:qc}) and every preprocessing stage completed for that film (fMRIPrep, the EEG segment, and the subject-native DiFuMo-64 atlas).
This yields $904$ subjects for \emph{Despicable Me} and $963$ for \emph{The Present}, with $870$ present in both and $997$ in at least one.
The pool is partitioned into subject-disjoint training, validation, and test splits (approximately 85\%, 5\%, and 10\%), and each subject retains the same role in both films.
Please refer to Tables~\ref{tab:cohort_sizes} and~\ref{tab:splits}.
\subsection{Preprocessing}
\label{subsec:preproc}

\paragraph{EEG preprocessing.}
We preprocess EEG following standard protocols for brain foundation models~\citep{jiang2024labram,el2025reve,wang2025cbramod}.
The film segment of each $500$\,Hz recording is re-referenced to the common average, high-pass filtered at $0.3$\,Hz to remove slow drifts, notch filtered at $60$\,Hz to remove power-line interference, and resampled to $200$\,Hz (see Appendix~\ref{app:impl}).

\begin{figure}[t!]
  \centering
  \includegraphics[width=0.95\linewidth]{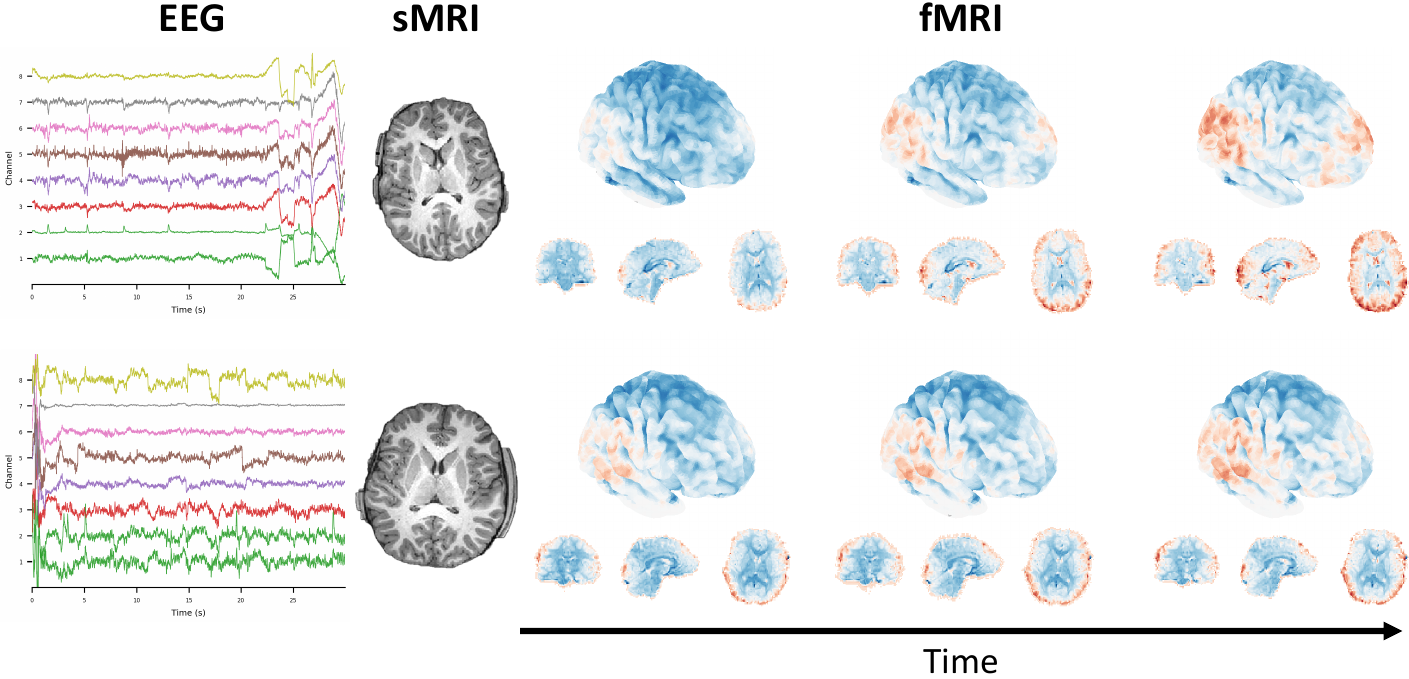}
  \caption{\textbf{Example of \benchmark.}
  \textbf{EEG:} a window of EEG recorded during the film
 (a representative subset of channels shown for visual clarity).
  \textbf{sMRI:} an axial slice of the subject-native, skull-stripped T1-weighted MP-RAGE used as structural input.
  \textbf{fMRI:} Activity at three time steps from the paired window. Top: 3D surface renderings project activity onto a shared template for visualization. Bottom: Orthogonal slices (sagittal, coronal, axial) display the same data in per-subject native space, highlighting differences in brain size, ventricle morphology, and cortical folding across rows.
  \benchmark releases all three modalities in subject-native anatomy.
  The template-surface 3D renderings here are used for visualization only.}
  \label{fig:samples}
\end{figure}

\paragraph{sMRI / fMRI preprocessing.}
Standard fMRI pipelines warp every subject onto a group template (\eg, MNI152), which removes per-subject anatomy and is unsuitable for the clinical settings
discussed in Section~\ref{subsec:native}.
\benchmark therefore preprocesses each subject entirely in their own space.
We preprocess structural and functional MRI with fMRIPrep~\citep{esteban2019fmriprep}, using
BOLD derivatives aligned to each subject's T1-weighted anatomical
space.
Each BOLD run is linearly detrended and high-pass filtered
at 0.008\,Hz over the full run, with its temporal mean restored.
No additional spatial smoothing or nuisance regression is applied.
Following temporal preprocessing, BOLD volumes are resampled using trilinear interpolation from their approximately 2.4-mm T1w-space grid onto a subject-centered, 2.4-mm isotropic grid of (72$\times$88$\times$72) voxels for model input, and the sMRI is resampled onto the same grid.
Per-subject MRIQC~\citep{esteban2017mriqc} summaries are released so that users can set their own criteria.
Mean framewise displacement has a median of $0.26$\,mm on \emph{Despicable Me} and $0.24$\,mm on \emph{The Present}, similar across splits (see Table~\ref{tab:qc}), and every sMRI--BOLD registration was checked visually.
Because targets retain unregressed motion and physiological noise uncorrelated with the EEG, we report benchmark results on both the full cohort and a low-motion subset (see Section~\ref{sec:exp}).

\subsection{Pairing EEG and fMRI in Movie Time}
\label{subsec:trimodal}
Each subject's EEG and fMRI recordings are aligned to movie time using onset markers, and each EEG window is paired with the fMRI frames that cover the same movie time.
In our default setting, a window spans $96$\,s of movie time, corresponding to $T_e = 19{,}200$ EEG samples (at $200$\,Hz) and $T_f = 120$ fMRI frames (at $\text{TR} = 0.8$\,s), and models may choose other windows or strides.
The subject's preprocessed sMRI is paired across all segments as the static structural input, forming training tuples $(\mathbf{x}^{\text{eeg}}, \mathbf{x}^{\text{sMRI}}, \mathbf{y})$ synchronized in movie time.
We release the scripts and configuration files that build these tuples from the public HBN release (Appendix~\ref{subsec:access}).
Figure~\ref{fig:samples} shows representative tuples from several subjects, illustrating both the per-subject anatomical variability \benchmark preserves and the heterogeneity of EEG and fMRI activity across the cohort.

\subsection{Evaluation Protocol}
\label{subsec:metrics}

We evaluate generated fMRI on held-out subjects.
All movie segments from test subjects are reserved exclusively for scoring, requiring models to generalize across unseen anatomy and individual functional responses to identical stimuli.
We report three families of metrics: voxel-level, functional structure, and temporal structure. Together, they capture differences in anatomy, connectivity, and dynamics.
Each metric is computed once per subject over the full scored sequence of $T$ frames, with one prediction per frame, and then averaged across subjects with equal weight.

\textbf{Voxel-level metrics.}
We report mean squared error (MSE), peak signal-to-noise ratio (PSNR), and structural similarity index measurement (SSIM)~\citep{wang2004ssim}.
We warp the DiFuMo-64 atlas~\citep{dadi2020fine} into each subject's native space and use its binarized support as the mask for all voxel metrics.
This mask restricts scoring to the brain regions the atlas covers, mostly gray matter, and excludes non-brain background, where errors would reward reproducing static anatomy rather than predicting activity.
These metrics quantify low-level intensity tracking but remain largely insensitive to higher-order temporal or network structure.

\textbf{Region-level temporal correlation.}
We measure how closely the predicted regional time courses follow the ground truth by their temporal correlation (temporal $r$).
Ground-truth and predicted fMRI volumes are reduced to $R{=}64$ regional time series $\mathbf{s}_r, \hat{\mathbf{s}}_r \in \R^{T}$ ($r \in \{1, \dots, R\}$) via DiFuMo-weighted spatial averaging.
We compute the Pearson correlation between ground-truth and predicted time series for each region over the full scored sequence and average across regions, yielding $\text{Temporal } r = \frac{1}{R} \sum_{r=1}^R \rho(\mathbf{s}_r, \hat{\mathbf{s}}_r)$.
Regions whose measured signal is constant are excluded, and a constant prediction scores zero.
Temporal $r$ captures whether the model recovers stimulus-evoked neural dynamics across localized functional areas.

\textbf{Region-level functional connectivity.}
We evaluate macro-scale functional organization using functional connectivity (FC) matrices $\mathbf{C}, \hat{\mathbf{C}} \in \mathbb{R}^{R \times R}$, defined as pairwise Pearson correlations between the $R$ regional time series over the full scored sequence.
We compare the two matrices across unique off-diagonal entries using Pearson correlation (FC $r$) and mean squared error, with $\text{FC MSE} = \frac{2}{R(R-1)} \sum_{i < j} (C_{ij} - \hat{C}_{ij})^2$.
FC $r$ measures agreement in relative connection patterns, while FC MSE captures absolute discrepancy. 
Both metrics characterize co-fluctuation structure independently of frame-by-frame temporal alignment.


\section{\model:  Anatomy-Conditioned EEG-to-fMRI Translation}\label{subsec:baseline}
\begin{figure}[t]
  \centering
    \centering
    \includegraphics[width=0.95\linewidth]{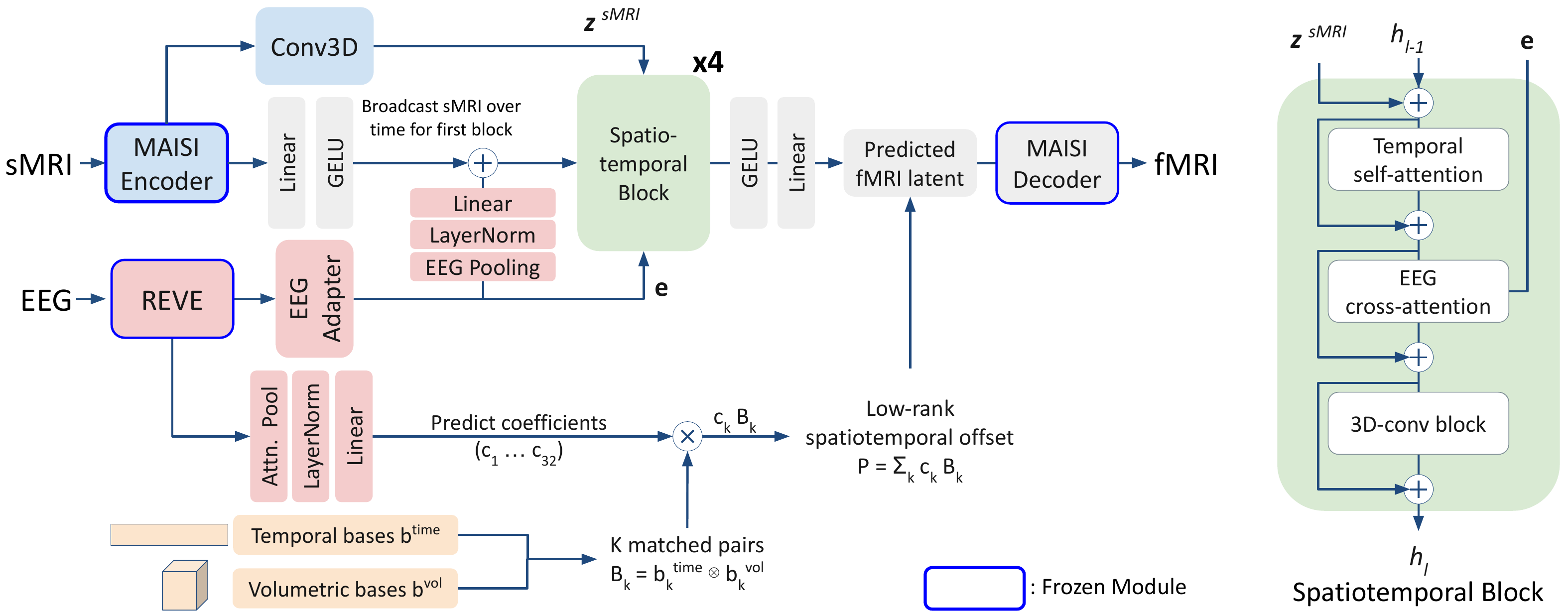}
  \caption{
\textbf{Architecture of \model.}
The sMRI latent supplies the anatomy of every frame, and the EEG conditions four spatiotemporal blocks (right) through cross-attention and sets the coefficients of a low-rank offset $\mathbf{P}$ added to the predicted latent.
  }
  \label{fig:architecture}
\end{figure}

We propose \model, a multimodal translation model that predicts 4D fMRI from paired EEG and subject-native sMRI.
The sMRI supplies the anatomy of every predicted frame, and the EEG drives how the frames change over time.
Figure~\ref{fig:architecture} shows the architecture of \model.

\subsection{Architecture}
The EEG is encoded with the frozen EEG foundation model REVE~\citep{el2025reve}, denoted $\mathcal{R}$, which processes the $96$\,s window as three consecutive $32$\,s chunks whose tokens are concatenated along time into the EEG latent $\mathbf{z}^{\text{eeg}} = \mathcal{R}(\mathbf{x}^{\text{eeg}})$, one sequence per electrode.
  A trainable EEG adapter $\mathcal{A}$ maps this latent to the EEG embedding $\mathbf{e} = \mathcal{A}(\mathbf{z}^{\text{eeg}})$, aligned with the $T_f$ fMRI frames.
  
Both MRI modalities are encoded with the pretrained MAISI 3D autoencoder~\citep{guo2024maisi}, whose frozen encoder $\mathcal{E}$ compresses the sMRI volume and each fMRI frame from $72{\times}88{\times}72$ voxels ($2.4$\,mm) to a $4{\times}18{\times}22{\times}18$ latent, and whose frozen decoder $\mathcal{D}$ maps latents back to volumes.
This gives the subject's sMRI latent $\mathbf{z}^{\text{sMRI}} = \mathcal{E}(\mathbf{x}^{\text{sMRI}})$ and the latent of the fMRI window $\mathbf{z} = \big(\mathcal{E}(\mathbf{y}_1), \dots, \mathcal{E}(\mathbf{y}_{T_f})\big) \in \R^{T_f \times 4 \times 18 \times 22 \times 18}$.
The sMRI latent is replicated across the $T_f$ frames and refined by four spatiotemporal blocks $F_1, \dots, F_4$, each conditioned on $\mathbf{e}$,
\begin{equation}
  \mathbf{h}^{(0)} = \mathbf{1}_{T_f} \otimes \mathbf{z}^{\text{sMRI}},
  \qquad
  \mathbf{h}^{(\ell)} = F_\ell\big(\mathbf{h}^{(\ell-1)}, \mathbf{e}\big), \quad \ell = 1, \dots, 4,
  \qquad
  \mathbf{h} = \mathbf{h}^{(4)}.
\label{eq:backbone}
\end{equation}
Each block contains self-attention across frames, a 3D convolution within each frame, and cross-attention to $\mathbf{e}$.
All $T_f$ frames are therefore predicted jointly from the whole $96$\,s EEG window rather than from separate $32$\,s chunks.

The EEG embedding predicts a single coefficient vector
$\mathbf{c} \in \mathbb{R}^{K}$, with $K=32$. The model learns a volumetric
basis $\mathbf{B}^{\text{vol}} \in \mathbb{R}^{4\cdot V \times K}$ and a temporal
basis $\mathbf{B}^{\text{time}} \in \mathbb{R}^{T_f \times K}$, where
$V = 18 \cdot 22 \cdot 18$ is the number of latent voxels, each with $4$ channels. Together, they form
a low-rank spatiotemporal offset
\begin{equation}
\mathbf{P}
= \mathbf{B}^{\text{vol}} \operatorname{diag}(\mathbf{c})
\big(\mathbf{B}^{\text{time}}\big)^{\top}
= \sum_{k=1}^{K} c_k\,
\mathbf{b}^{\text{vol}}_k
\big(\mathbf{b}^{\text{time}}_k\big)^{\top}
\in \mathbb{R}^{4\cdot V \times T_f},
\label{eq:offset}
\end{equation}
where $\mathbf{b}^{\text{vol}}_k$ and $\mathbf{b}^{\text{time}}_k$ are the
$k$-th columns of $\mathbf{B}^{\text{vol}}$ and $\mathbf{B}^{\text{time}}$,
respectively. Each of the $K$ components pairs a learned volumetric pattern
with a learned time course, and its strength is set by the corresponding
EEG-predicted coefficient $c_k$. The offset thus gives the EEG a direct path
to the prediction that bypasses the spatiotemporal blocks, with the basis
components shared across subjects.
The predicted fMRI latent $\hat{\mathbf{z}}$ and the predicted volumes $\hat{\mathbf{y}}$ of Eq.(\ref{eq:task}) are then
\begin{equation}
\hat{\mathbf{z}} = \operatorname{MLP}(\mathbf{h}) + \textbf{P},
\qquad
\hat{\mathbf{y}}_t = \mathcal{D}(\hat{\mathbf{z}}_t), \quad t = 1, \dots, T_f.
\label{eq:pred}
\end{equation}
Appendix~\ref{app:architecture} details the EEG adapter and the spatiotemporal blocks.

\subsection{Objective}
\model is trained with a latent reconstruction loss and a regional time-series loss, which supervise temporal dynamics without decoding latents into volumes. We derive regional signals $\mathbf{S}(\mathbf{z}) \in \R^{R \times T_f}$ by pooling latent channels under the subject-native DiFuMo-64 maps projected onto the latent grid, then combining the channels with fixed weights $\mathbf{W} \in \R^{R \times 4}$ fitted on training subjects (Appendix~\ref{app:impl}). Let $\mathbf{s}_ r(\mathbf{z}) \in \R^{T_f}$ denote region $r$'s time series. These losses avoid backpropagating through the frozen MAISI decoder for every frame, which would be prohibitively expensive.

With Pearson correlation $\rho$, the two losses are
\begin{equation}
\begin{aligned}
\mathcal{L}_{\text{mse}} &= \|\hat{\mathbf{z}} - \mathbf{z}\|_2^2,
\qquad
\mathcal{L}_{\text{corr}} = \frac{1}{R}\sum_{r=1}^{R} \Big(1 - \rho\big(\mathbf{s}_r(\hat{\mathbf{z}}),\, \mathbf{s}_r(\mathbf{z})\big)\Big),
\end{aligned}
\label{eq:losses}
\end{equation}
$\mathcal{L}_{\text{mse}}$ constrains the absolute intensity and the static anatomy of the prediction, and $\mathcal{L}_{\text{corr}}$ matches the time course of each region up to a positive scale and an offset.
The total loss is
\begin{equation}
\mathcal{L} = \lambda_{\text{mse}} \mathcal{L}_{\text{mse}} + \lambda_{\text{corr}} \mathcal{L}_{\text{corr}}
\label{eq:loss}
\end{equation}
with $\lambda_{\text{mse}} = 2$, and $\lambda_{\text{corr}} = 1$ selected from $\{0.5, 1, 2\}$ on the validation set.
Appendix~\ref{supp:loss} shows an ablation study on the objective function.

\section{Experiment}
\label{sec:exp}

\subsection{Experimental Details}\label{sec:details}

\textbf{Baselines.}
We compare \model (see Section~\ref{subsec:baseline}) with four recent EEG-to-fMRI models, UnEBOLT~\citep{li2026unebolt}, E2fNet~\citep{roos2025e2fnet}, NT-ViT~\citep{lanzino2024nt}, and Spec2VolCAMU-Net~\citep{he2025spec2vol} trained on \benchmark using their released code. All four models predict one fMRI frame at a time from a short EEG window and use neither MRI nor stimulus conditioning.
We apply them at each frame, whereas \model predicts all $T_f$ frames in a window at once. UnEBOLT and E2fNet use the preceding $16$\,s of EEG. UnEBOLT uses a LaBraM-initialized backbone~\citep{jiang2024labram} to predict ROIs, mapping EEG projected to its 26-channel montage to 64 DiFuMo signals. Since it only predicts ROIs, we evaluate it only on ROI and connectivity metrics. E2fNet maps magnitude spectra from the EEG window to a whole-brain volume, with its decoder resized to our $72{\times}88{\times}72$ grid.
NT-ViT maps spectrograms of the EEG recorded during a single TR ($0.8$\,s) to the concurrent volume, and Spec2VolCAMU-Net maps spectrograms of the preceding $16$\,s of EEG to a single volume, both on our grid.
All four retain their released objectives on \benchmark.

\textbf{Training.}
Each model is trained and evaluated on a single film, \emph{Despicable Me} (DM) or \emph{The Present} (TP), under the same subject-disjoint splits.
\model trains on $96$\,s windows with a $4$\,s stride, each pairing $120$ fMRI frames with the EEG spanning the same movie time (see Section~\ref{subsec:task}), for $20$ epochs on one NVIDIA H100 GPU with an exponential moving average of the weights.
UnEBOLT, E2fNet, and Spec2VolCAMU-Net train on every frame that has $16$\,s of measured EEG history, and NT-ViT trains on every frame.
We select the best checkpoint for each model using validation performance, full-sequence temporal $r$ for \model, loss for UnEBOLT, and SSIM for E2fNet, NT-ViT, and Spec2VolCAMU-Net, following the original implementation.
Table~\ref{tab:training_config} lists the training settings of all five models.
The experiments use the full per-film cohorts, $904$ (DM) and $963$ (TP) subjects with $787/40/77$ and $841/40/82$ training, validation, and test subjects.

\textbf{Evaluation.}
All models are trained across five random seeds, and we report the mean and standard deviation for each metric.
For \model and NT-ViT, we use frames $0$ to $199$ for \emph{Despicable Me} and $0$ to $239$ for \emph{The Present}. Since the other baselines need $16$\,s of measured EEG before their first prediction, we do not evaluate on the first $20$ frames for them.
\model predicts $96$\,s windows sliding by $4$\,s, each window is decoded, and overlapping decoded volumes are averaged at every frame before scoring.
Results are reported for the full test cohort, and Appendix Table~\ref{tab:movie_results_lowmotion} repeats them for runs whose fMRIPrep framewise displacement (FD), averaged over the EEG-paired frames (frames $0$--$212$ for DM, the whole run for TP), is below $0.2$\,mm, without frame censoring.

\subsection{Partial Recovery of Movie-Related BOLD Structure}\label{subsec:quant}

\begin{table}[t!]
\centering
\caption{Held-out test performance per movie condition, averaged across subjects.
Cohort sizes are $77$ (DM) and $82$ (TP).
Both \model variants use reconstruction and regional correlation losses.
DiFuMo-64 is used for region-level evaluation.
Bold denotes the best mean per movie and metric.
$^\dagger$ UnEBOLT predicts ROI signals only, so voxel-level metrics are not applicable. \model w/o sMRI receives the MNI152 template in place of subject specific sMRI.
}
\label{tab:movie_results}
\resizebox{\linewidth}{!}{%
\setlength{\tabcolsep}{2.5pt}
\begin{tabular}{@{}llrrrrrr@{}}
\toprule
\multirow{2}{*}{Movie} & \multirow{2}{*}{Model} & \multicolumn{3}{c}{Voxel-level} & \multicolumn{3}{c}{Region-level (DiFuMo-64)} \\
\cmidrule(lr){3-5} \cmidrule(lr){6-8}
& & MSE ($\times 10^{-3}$) $\downarrow$ & PSNR $\uparrow$ & SSIM $\uparrow$ & Temporal $r$ $\uparrow$ & FC $r$ $\uparrow$ & FC MSE $\downarrow$ \\
\midrule
\multirow{6}{*}{DM} & UnEBOLT & ---$^\dagger$ & --- & --- & $0.065 \pm 0.005$ & $0.154 \pm 0.032$ & $0.216 \pm 0.019$ \\
& E2fNet & $12.39 \pm 0.76$ & $19.87 \pm 0.25$ & $0.647 \pm 0.010$ & $-0.020 \pm 0.009$ & $0.109 \pm 0.061$ & $0.259 \pm 0.060$ \\
& NT-ViT & $11.55 \pm 0.22$ & $20.27 \pm 0.05$ & $0.661 \pm 0.004$ & $0.019 \pm 0.008$ & $0.136 \pm 0.036$ & $0.316 \pm 0.004$ \\
& Spec2VolCAMU-Net & $11.68 \pm 0.23$ & $20.16 \pm 0.06$ & $0.677 \pm 0.000$ & $0.001 \pm 0.001$ & $0.123 \pm 0.003$ & $0.300 \pm 0.003$ \\
& \model w/o sMRI & $11.90 \pm 0.17$ & $20.04 \pm 0.05$ & $0.633 \pm 0.002$ & $0.331 \pm 0.003$ & $0.296 \pm 0.060$ & $0.247 \pm 0.018$ \\
& \model (ours) & $\mathbf{8.02 \pm 0.18}$ & $\mathbf{22.31 \pm 0.07}$ & $\mathbf{0.805 \pm 0.001}$ & $\mathbf{0.332 \pm 0.005}$ & $\mathbf{0.305 \pm 0.013}$ & $\mathbf{0.215 \pm 0.010}$ \\
\midrule
\multirow{6}{*}{TP} & UnEBOLT & ---$^\dagger$ & --- & --- & $0.082 \pm 0.010$ & $0.190 \pm 0.017$ & $0.248 \pm 0.024$ \\
& E2fNet & $13.99 \pm 1.26$ & $19.44 \pm 0.40$ & $0.632 \pm 0.020$ & $-0.011 \pm 0.012$ & $0.134 \pm 0.067$ & $0.236 \pm 0.056$ \\
& NT-ViT & $13.24 \pm 0.68$ & $19.76 \pm 0.19$ & $0.645 \pm 0.001$ & $0.024 \pm 0.015$ & $0.075 \pm 0.039$ & $0.317 \pm 0.001$ \\
& Spec2VolCAMU-Net & $12.45 \pm 0.23$ & $19.97 \pm 0.06$ & $0.665 \pm 0.001$ & $0.000 \pm 0.002$ & $0.128 \pm 0.006$ & $0.297 \pm 0.003$ \\
& \model w/o sMRI & $11.60 \pm 0.18$ & $20.16 \pm 0.07$ & $0.624 \pm 0.004$ & $\mathbf{0.313 \pm 0.009}$ & $0.213 \pm 0.015$ & $0.251 \pm 0.014$ \\
& \model (ours) & $\mathbf{7.59 \pm 0.04}$ & $\mathbf{22.46 \pm 0.04}$ & $\mathbf{0.786 \pm 0.001}$ & $0.307 \pm 0.006$ & $\mathbf{0.214 \pm 0.003}$ & $\mathbf{0.212 \pm 0.005}$ \\
\bottomrule
\end{tabular}%
}
\end{table}

Table~\ref{tab:movie_results} compares the four baselines on the same held-out test subjects.
\model reaches a temporal correlation of $0.332$ on \emph{Despicable Me} and $0.307$ on \emph{The Present}, whereas UnEBOLT stays below $0.1$.
It also produces the most accurate volumes, with a PSNR $2$ to $3$\,dB above those of the other volumetric predictors, E2fNet, NT-ViT, and Spec2VolCAMU-Net.
These baselines reach SSIM values of $0.63$ to $0.68$, while their temporal correlations remain near zero, indicating that their predicted volumes resemble the ground truth in structure without tracking its temporal activity, as anticipated in Section~\ref{sec:intro}.
While connectivity varies less across models, \model still outperforms baselines across metrics and movies.

\model with a constant MNI152 brain template instead of the subject-specific sMRI is comparable to the baselines on the voxel-level metrics and clearly outperforms them on temporal correlation and functional connectivity correlation.
Using the subject's sMRI improves all three voxel metrics, and PSNR increases from $20.04$ to $22.31$\,dB on \emph{Despicable Me} and from $20.16$ to $22.46$\,dB on \emph{The Present}.
Nevertheless, \model can be used without the subject's sMRI.

\begin{figure}[t]
  \centering
    \centering
      \includegraphics[width=\linewidth]{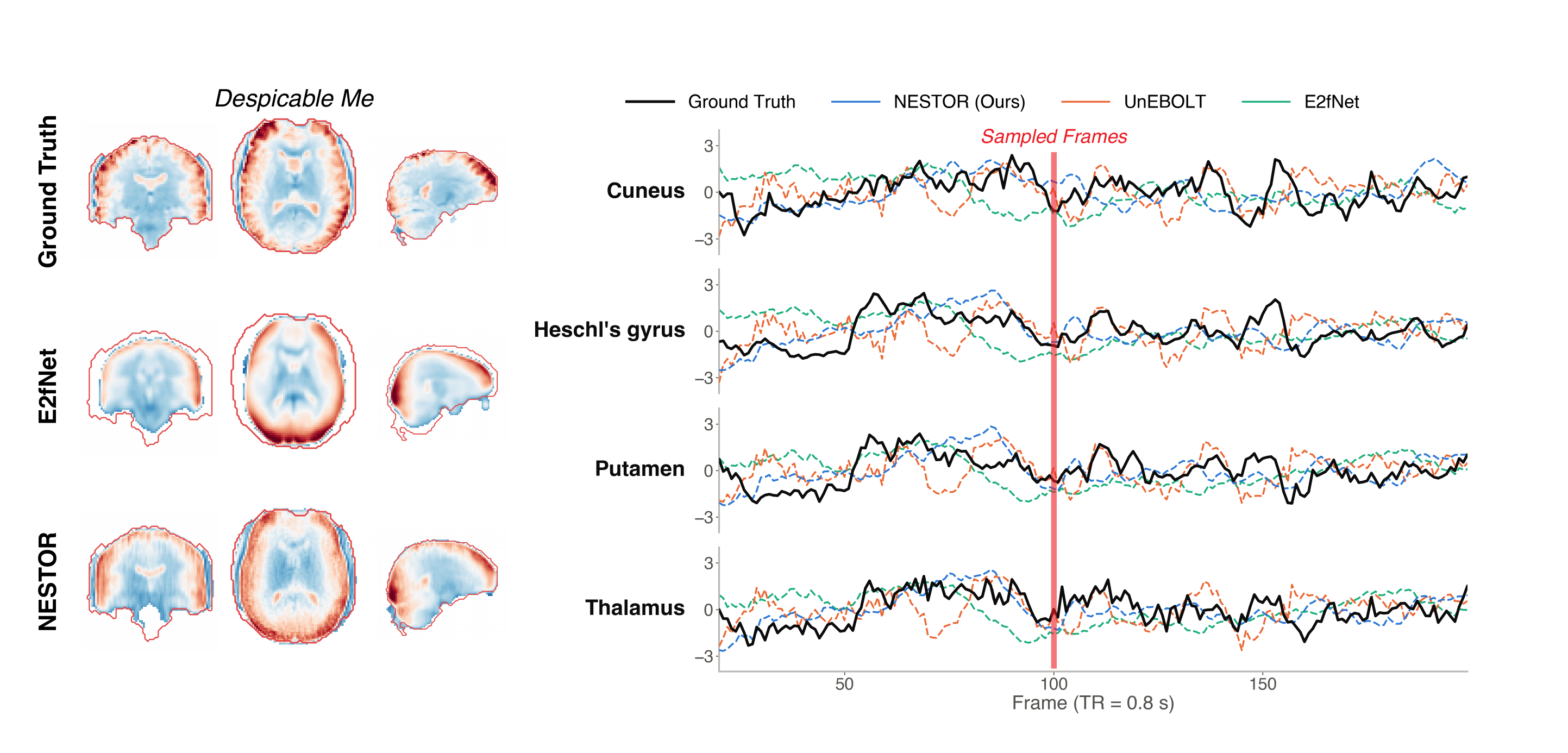}
  \caption{
\textbf{Qualitative results on \textit{Despicable Me}.} Left: Representative sagittal, coronal, and axial slices at $t = 80$\,s for ground-truth fMRI and predictions from E2fNet and NESTOR. The red border represents the silhouette of the ground truth brain. Right: Ground-truth and predicted DiFuMo-64 regional time courses across four representative regions (Cuneus, Heschl’s gyrus, Putamen, and Thalamus). The vertical line indicates the time frame corresponding to the volumes displayed on the left.
  }
  \label{fig:qualitative}
  
\end{figure}

On low-motion runs, the temporal correlation rises to $0.400$ and $0.438$ for \model and to $0.087$ and $0.111$ for UnEBOLT, while the other baselines remain below $0.06$~(see Appendix~\ref{app:lowmotion}).
On \emph{Despicable Me}, the 129-channel frozen-REVE variant of UnEBOLT improves temporal correlation from 0.065 to 0.077 and FC correlation from 0.154 to 0.219, while FC MSE increases from 0.216 to 0.224 (see Appendix~\ref{app:eeg_controls}).
\model also receives the subject's sMRI and a longer EEG context than the framewise baselines, so these gaps reflect differences in input as well as in architecture. 
Figure~\ref{fig:qualitative} shows qualitative results.

\subsection{Zero-Shot Transfer}
\label{subsec:zeroshot}
To test whether \model relies on memorizing the specific stimulus rather than learning a general mapping from EEG and sMRI to fMRI, we train it on one film and evaluate it zero-shot on the other film's held-out test set (Table~\ref{tab:zeroshot}).
Compared with training on the target film, mean temporal correlation decreases from $0.332$ to $0.292$ on \emph{Despicable Me} and from $0.307$ to $0.289$ on \emph{The Present}.
On \emph{The Present}, PSNR remains $22.46$\,dB at the displayed precision, while FC MSE increases from $0.212$ to $0.254$.
Appendix~\ref{app:cross_movie} extends the cross-movie evaluation to the four baselines and the NESTOR variant w/o sMRI.

\begin{table}[t!]
\centering
\caption{
Zero-shot cross-stimulus transfer performance of \model.
Models trained on one movie condition are evaluated on both test conditions without target-film fine-tuning (DM: \textit{Despicable Me}; TP: \textit{The Present}).
Values are means $\pm$ sample standard deviations across five training runs.
Best mean results for each test movie are shown in bold, including ties at the displayed precision.
}
\vspace{-0.1cm}
\label{tab:zeroshot}
\resizebox{0.95\linewidth}{!}{%
\begin{tabular}{crrrrrr}
\toprule
\multirow{2}{*}{\makecell{Movie\\(Train $\rightarrow$ Test)}} & \multicolumn{3}{c}{Voxel-level} & \multicolumn{3}{c}{Region-level (DiFuMo-64)} \\
\cmidrule(lr){2-4} \cmidrule(lr){5-7}
& MSE ($\times 10^{-3}$) $\downarrow$ & PSNR $\uparrow$ & SSIM $\uparrow$ & Temporal $r$ $\uparrow$ & FC $r$ $\uparrow$ & FC MSE $\downarrow$ \\
\midrule
DM $\rightarrow$ DM & $\mathbf{8.02 \pm 0.18}$ & $\mathbf{22.31 \pm 0.07}$ & $\mathbf{0.805 \pm 0.001}$ & $\mathbf{0.332 \pm 0.005}$ & $\mathbf{0.305 \pm 0.013}$ & $\mathbf{0.215 \pm 0.010}$ \\[3pt]
TP $\rightarrow$ DM & $8.58 \pm 0.16$ & $21.99 \pm 0.08$ & $0.800 \pm 0.001$ & $0.292 \pm 0.009$ & $0.294 \pm 0.008$ & $0.234 \pm 0.005$ \\
\midrule
TP $\rightarrow$ TP & $\mathbf{7.59 \pm 0.04}$ & $\mathbf{22.46 \pm 0.04}$ & $0.786 \pm 0.001$ & $\mathbf{0.307 \pm 0.006}$ & $\mathbf{0.214 \pm 0.003}$ & $\mathbf{0.212 \pm 0.005}$ \\[3pt]
DM $\rightarrow$ TP & $7.60 \pm 0.06$ & $\mathbf{22.46 \pm 0.03}$ & $\mathbf{0.789 \pm 0.001}$ & $0.289 \pm 0.007$ & $0.184 \pm 0.016$ & $0.254 \pm 0.011$ \\
\bottomrule
\end{tabular}%
}
\end{table}


\section{Discussion}
\label{sec:conclusion}

We introduced \benchmark, a benchmark for predicting 4D fMRI in native anatomy from EEG and structural MRI, and proposed \model, which takes the anatomy of each predicted volume from the sMRI and its changes over time from the EEG.
Aligning separately recorded EEG and fMRI through a shared film scales \benchmark to over $900$ subjects per film.
\model achieves the best scores on all metrics in both films compared to existing EEG-to-fMRI models and transfers to other movie-watching data without additional training (\ie, zero-shot transfer).
Our results generalize to unseen subjects and stimuli even when using non-simultaneous EEG and fMRI recordings.
While such recordings have been shown to capture shared neural responses~\citep{cichy2020fusion,haufe2018common}, attention, arousal, fatigue, and spontaneous activity may still differ across sessions~\citep{dmochowski2012correlated}.
Extending \benchmark to additional paradigms, such as active tasks or resting state, and adding simultaneous recordings would demonstrate further robustness and generalization.
The principle underlying \model, whereby structural MRI provides anatomy and EEG provides temporal dynamics, may extend to other combinations of neuroimaging modalities.

\section*{AI Use Statement}
\label{app:llm}

In this work, we used generative AI tools solely for assistance in formatting, grammatical polishing, and editing of the manuscript.
All AI-assisted text was thoroughly reviewed and proofread by the authors, who take full responsibility for the final content of this work.

\section*{Acknowledgement}
This work was supported by the Flemish Government under the AI Research Program, METHUSALEM grant METH/26/003 (Methusalem-BioMedAI-Explainable and generative AI for accelerating biomedical discoveries: from genome to function), VLAIO project HBC.2025.0582 (MediSynth), and FWO Research Project G046925N (Task- and device-agnostic Artificial Intelligence for EEG analysis). This work was also supported by the MIT-Belgium KU Leuven Seed Fund, part of the MIT Global Seed Funds\footnote{\url{https://cis.mit.edu/opportunities/seed-funding/available-funds/gsf-belgium}}, through the MIT-Belgium program\footnote{\url{https://cis.mit.edu/regions/europe/mit-belgium}}.

\bibliography{references}
\bibliographystyle{iclr2027_conference}

\appendix

\section{Cohort Details}
\label{app:cohort}

\begin{figure}[t]
  \centering
  \includegraphics[width=\linewidth]{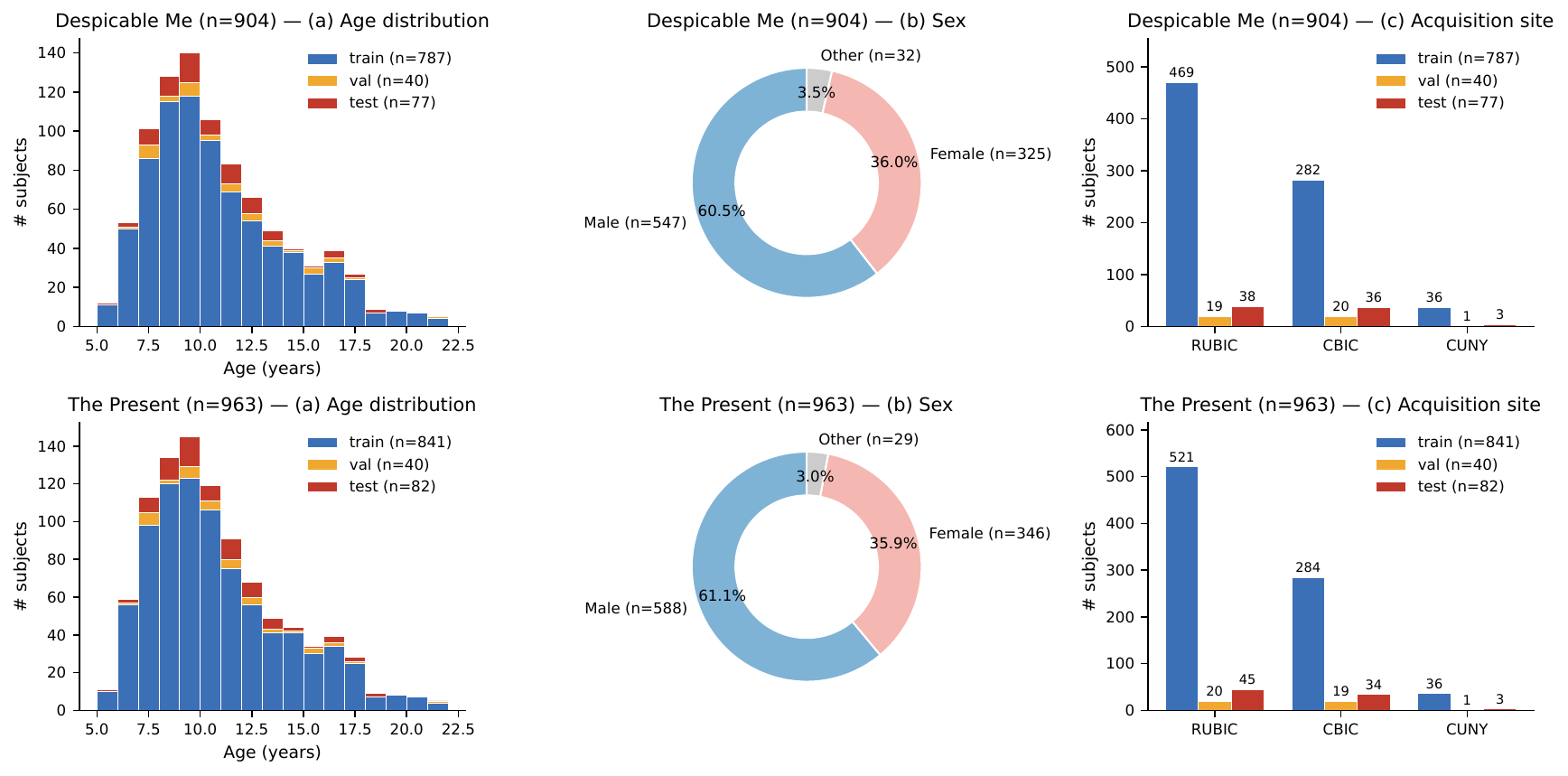}
  \caption{\textbf{Per-film demographic breakdown.}
    Top row: \emph{Despicable Me} ($n{=}904$). Bottom row: \emph{The Present} ($n{=}963$). Same columns in each row: (a) age distribution stacked by that film's train/val/test split, (b) sex composition, (c) per-site subject counts by split.
        }
  \label{fig:cohort_overview_perfilm}
\end{figure}

\begin{figure}[t]
  \centering
  \includegraphics[width=\linewidth]{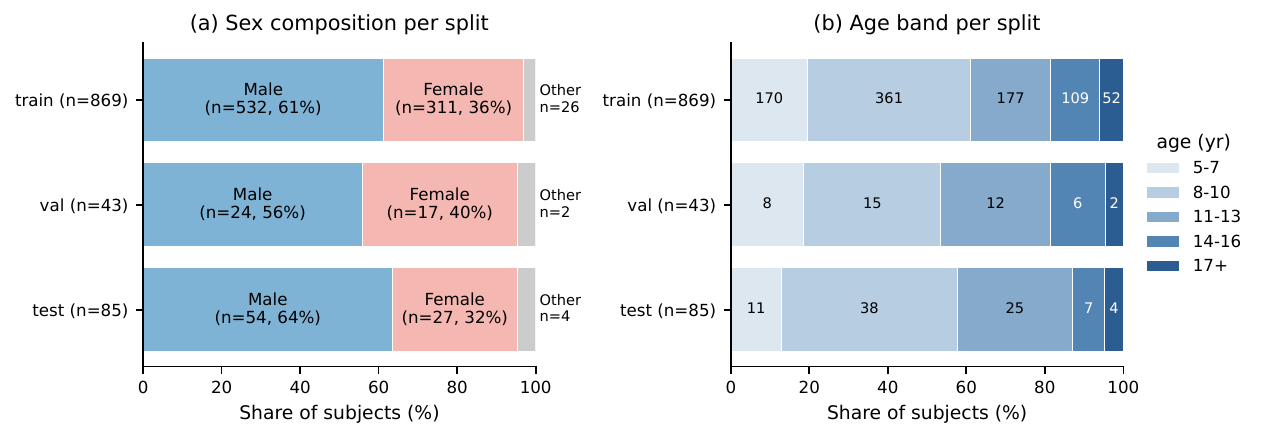}
  \caption{\textbf{Splits are demographically aligned.}
    (a) Sex composition is matched across train, val, and test (within $\pm 6$\,pp of the cohort mean of $61.2\%$ Male).
    The small grey segments are the $32$ self-reported \emph{Other} subjects.
    (b) Age-band composition is likewise matched: each split is dominated by the $8$--$13$\,yr range that constitutes the bulk of HBN, with consistent tails at the $5$--$7$\,yr and $14+$\,yr ends.
    These matched marginals support the design of subject-disjoint, demographically comparable evaluation splits.
  }
  \label{fig:splits_breakdown}
\end{figure}

The two per-film cohorts of \benchmark inherit HBN's transdiagnostic design.
Beyond the age, sex, and site summaries reported in ~(\ref{tab:cohort_sizes}) , the union of the two cohorts ($n{=}997$) is racially and ethnically heterogeneous ($503$ White, $119$ Black, $26$ Asian, $184$ Other, $165$ unreported, $249$ Hispanic or Latino, $639$ non-Hispanic, $109$ unreported) and predominantly right-handed ($832/997$ Right, $123$ Left, $10$ Ambidextrous, $32$ unreported) as shown in Figures~\ref{fig:cohort_overview_perfilm} and~\ref{fig:splits_breakdown}.
HBN additionally provides harmonized bifactor scores across four dimensions (a general $p$-factor along with internalizing, externalizing, and attention-specific factors), available for $943$--$947$ of the $997$ union subjects depending on the dimension, as the remainder are missing from the released participant table.
Each score is a population z-score, so a value of $0$ corresponds to the HBN mean, positive values to elevated symptomatology, and negative values to below-average symptomatology.
The cohort spans the full clinical-to-typical spectrum on every dimension, and the train/val/test partition covers the same range on each.

\begin{table}[t]
\centering
\caption{Per-film cohorts and their subject-disjoint splits.
A single subject-level partition of the $997$-subject union pool ($869/43/85$) is intersected with each film's cohort to produce the per-film train/val/test splits, so a subject holds the same role in both films.
The last row counts subjects present in both films. These are the splits used in every experiment of Section~\ref{sec:exp}.
}
\label{tab:cohort_sizes}
\begin{tabular}{lrrrr}
\toprule
Cohort & Train & Val & Test & Total \\
\midrule
\emph{Despicable Me} & $787$ & $40$ & $77$ & $904$ \\
\emph{The Present}   & $841$ & $40$ & $82$ & $963$ \\
Both films (subset)   & $759$ & $37$ & $74$ & $870$ \\
\bottomrule
\end{tabular}
\end{table}

\begin{table}[t]
\centering
\small
\caption{Demographics of the shared partition on the union pool ($n{=}997$). Sex includes HBN's self-reported \emph{Other} category. Sites: RUBIC=Rutgers, CBIC=CitiGroup/Cornell, CUNY=City University of New York.
Staten Island contributes no paired sessions and is omitted.
}
\label{tab:splits}
\resizebox{0.85\linewidth}{!}{
\begin{tabular}{lrrrrrrr}
\toprule
Split & \# Subj. & \# M / F / Oth. & Age median & Age range & RUBIC & CBIC & CUNY \\
\midrule
Train & $869$ & $532 / 311 / 26$ & $10.1$ & $5.0$--$21.9$ & $539$ & $294$ & $36$ \\
Val & $43$ & $24 / 17 / 2$ & $10.3$ & $6.9$--$21.2$ & $22$ & $20$ & $1$ \\
Test & $85$ & $54 / 27 / 4$ & $10.1$ & $5.5$--$18.9$ & $46$ & $36$ & $3$ \\
Total & $997$ & $610 / 355 / 32$ & $10.1$ & $5.0$--$21.9$ & $607$ & $350$ & $40$ \\
\bottomrule
\end{tabular}
}
\end{table}

\begin{table}[t]
\centering
\small
\caption{Quality-control summaries by film and split. fMRI rows use the MRIQC metrics~\citep{esteban2017mriqc} distributed with HBN~\citep{alexander2017open} on the given film's run (FD denotes mean framewise displacement, TSNR temporal signal-to-noise ratio), sMRI rows MRIQC T1-weighted metrics restricted to the same per-film cohort (CNR contrast-to-noise ratio). Values are median (IQR) or percentage of subjects, and the first row of each block is the number of subjects with the metric available, since HBN's MRIQC tables are incomplete. Motion is substantial for this pediatric cohort. Users can threshold on the released summaries without changing the splits.}
\label{tab:qc}
\resizebox{\linewidth}{!}{%
\begin{tabular}{lllcccc}
\toprule
Film & Modality & Metric & Train & Validation & Test & Total \\
\midrule
\multirow{7}{*}{\emph{Despicable Me}} & \multicolumn{2}{l}{\# subjects in cohort} & $787$ & $40$ & $77$ & $904$ \\
\cmidrule(lr){2-7}
 & \multirow{4}{*}{fMRI} & subjects with MRIQC & $671$ & $32$ & $68$ & $771$ \\
 & & FD mean (mm) & $0.26$ ($0.17$--$0.46$) & $0.27$ ($0.16$--$0.48$) & $0.30$ ($0.18$--$0.47$) & $0.26$ ($0.17$--$0.46$) \\
 & & FD mean $>0.5$\,mm & $23\%$ & $25\%$ & $24\%$ & $23\%$ \\
 & & TSNR & $22.0$ ($14.5$--$29.4$) & $19.6$ ($14.8$--$29.2$) & $21.2$ ($13.6$--$29.7$) & $21.8$ ($14.4$--$29.4$) \\
\cmidrule(lr){2-7}
 & \multirow{2}{*}{sMRI} & subjects with MRIQC & $713$ & $36$ & $72$ & $821$ \\
 & & T1w CNR & $1.57$ ($1.26$--$1.80$) & $1.54$ ($1.22$--$1.73$) & $1.53$ ($1.26$--$1.78$) & $1.56$ ($1.26$--$1.79$) \\
\midrule
\multirow{7}{*}{\emph{The Present}} & \multicolumn{2}{l}{\# subjects in cohort} & $841$ & $40$ & $82$ & $963$ \\
\cmidrule(lr){2-7}
 & \multirow{4}{*}{fMRI} & subjects with MRIQC & $720$ & $34$ & $73$ & $827$ \\
 & & FD mean (mm) & $0.23$ ($0.16$--$0.40$) & $0.26$ ($0.16$--$0.46$) & $0.24$ ($0.19$--$0.42$) & $0.24$ ($0.17$--$0.41$) \\
 & & FD mean $>0.5$\,mm & $19\%$ & $21\%$ & $19\%$ & $19\%$ \\
 & & TSNR & $26.8$ ($18.9$--$34.4$) & $26.6$ ($17.9$--$33.8$) & $25.7$ ($17.5$--$29.7$) & $26.8$ ($18.7$--$34.0$) \\
\cmidrule(lr){2-7}
 & \multirow{2}{*}{sMRI} & subjects with MRIQC & $762$ & $36$ & $78$ & $876$ \\
 & & T1w CNR & $1.57$ ($1.26$--$1.81$) & $1.54$ ($1.22$--$1.76$) & $1.56$ ($1.27$--$1.83$) & $1.57$ ($1.26$--$1.81$) \\
\bottomrule
\end{tabular}%
}
\end{table}

\section{Architecture Details of \model}
\label{app:architecture}

This section details the EEG adapter $\mathcal{A}$ and the spatiotemporal blocks $F_1, \dots, F_4$ of Section~\ref{subsec:baseline}, using its notation.
All hidden features have width $d{=}128$.

\subsection{EEG Adapter}
\label{app:arch_eeg}

REVE~\citep{el2025reve} splits each $32$\,s chunk of $200$\,Hz EEG into $35$ overlapping $1$\,s patches and encodes every patch of every electrode into a $512$-dimensional token.
The $96$\,s window thus gives $\mathbf{z}^{\text{eeg}} \in \R^{C \times P \times 512}$ with $C{=}129$ electrodes and $P{=}105$ tokens per electrode, and $\mathbf{z}^{\text{eeg}}_j \in \R^{P \times 512}$ denotes the tokens of electrode $j$.
For each electrode, the adapter computes
\begin{equation}
\mathbf{e}_{j} = \operatorname{Interp}_{P \to T_f}\Big(\operatorname{FC}\big(\operatorname{LN}(\mathbf{z}^{\text{eeg}}_{j})\big) + \boldsymbol{\epsilon}_j\Big) \in \R^{T_f \times d},
\label{eq:app_adapter}
\end{equation}
where $\operatorname{LN}$ is layer normalization, $\operatorname{FC}$ is a linear layer followed by GELU, $\boldsymbol{\epsilon}_j \in \R^{d}$ is a learned embedding of electrode $j$, and $\operatorname{Interp}_{P \to T_f}$ interpolates linearly along time from the $P$ token times to the $T_f$ frame times.
We write $\mathbf{e}_{t,j} \in \R^{d}$ for the $t$-th row of $\mathbf{e}_j$ and $\mathbf{e}_t = (\mathbf{e}_{t,1}, \dots, \mathbf{e}_{t,C})$ for the $C$ electrode tokens of frame $t$.

\subsection{Spatiotemporal Blocks}
\label{app:arch_blocks}

For $\ell \geq 1$, the hidden representation $\mathbf{h}^{(\ell)} \in \R^{T_f \times V \times d}$ holds one feature vector per frame and latent voxel.
Before its first update, $F_1$ maps the replicated sMRI latent to width $d$ and adds an EEG shift and positional embeddings,
\begin{equation}
\mathbf{h}_{t,v} \leftarrow \operatorname{FC}\big(\mathbf{z}^{\text{sMRI}}_{v}\big) + \operatorname{Lin}\big(\operatorname{LN}(\bar{\mathbf{e}}_t)\big) + \mathbf{p}^{\text{space}}_v + \mathbf{p}^{\text{time}}_t,
\qquad
\bar{\mathbf{e}}_t = \frac{1}{C}\sum_{j=1}^{C} \mathbf{e}_{t,j},
\label{eq:app_init}
\end{equation}
where $\mathbf{z}^{\text{sMRI}}_{v} \in \R^{4}$ is the sMRI latent at voxel $v$.
The second term shifts all voxels of frame $t$ by the same vector.
For the positional embeddings, each voxel coordinate and the frame index are normalized to $[0,1]$ and encoded by $256$ sinusoidal features $\omega(\cdot)$ with frequencies $10000^{-k/128}$, $k = 0, \dots, 127$.
A separate two-layer perceptron $f_i$ with SiLU~\citep{elfwing2018sigmoid} then maps these features to width $d$ for each axis $i$,
\begin{equation}
\mathbf{p}^{\text{space}}_v = \sum_{i=1}^{3} f_i\big(\omega(\xi_{v,i})\big),
\qquad
\mathbf{p}^{\text{time}}_t = f_4\Big(\omega\big(\tfrac{t-1}{T_f-1}\big)\Big),
\label{eq:app_pos}
\end{equation}
where $(\xi_{v,1}, \xi_{v,2}, \xi_{v,3})$ are the normalized coordinates of voxel $v$.
The temporal embedding thus encodes the position of a frame within the window, not within the film.

Each block $F_\ell$ then applies four updates in sequence,
\begin{align}
\mathbf{h} &\leftarrow \big(\mathbf{h} + \gamma(\mathbf{z}^{\text{sMRI}})\big) \odot (\mathbf{1} + \boldsymbol{\sigma}_\ell) + \boldsymbol{\beta}_\ell, \label{eq:app_smri}\\
\mathbf{h}_{:,v} &\leftarrow \mathbf{h}_{:,v} + \operatorname{MHA}\big(\operatorname{LN}(\mathbf{h}_{:,v}),\, \operatorname{LN}(\mathbf{h}_{:,v})\big), && v = 1, \dots, V, \label{eq:app_self}\\
\mathbf{h}_{t,:} &\leftarrow \mathbf{h}_{t,:} + \operatorname{MHA}\big(\operatorname{LN}(\mathbf{h}_{t,:}),\, \operatorname{LN}(\mathbf{e}_{t})\big), && t = 1, \dots, T_f, \label{eq:app_cross}\\
\mathbf{h}_{t,:} &\leftarrow \mathbf{h}_{t,:} + \operatorname{ConvBlock}(\mathbf{h}_{t,:}), && t = 1, \dots, T_f. \label{eq:app_conv}
\end{align}
Here $\mathbf{h}_{:,v} \in \R^{T_f \times d}$ and $\mathbf{h}_{t,:} \in \R^{V \times d}$ are the features of voxel $v$ across frames and of frame $t$ across voxels.
$\operatorname{MHA}(\mathbf{X}, \mathbf{Y})$ is multi-head attention with $8$ heads, queries from $\mathbf{X}$, and keys and values from $\mathbf{Y}$, and each $\operatorname{LN}$ has its own parameters.

Let $\operatorname{Conv}^{k}_{a \to b}$ denote a $k{\times}k{\times}k$ convolution from $a$ to $b$ channels.
The first update injects the anatomy into every block through the encoder $\gamma = \operatorname{Conv}^{1}_{32 \to d} \circ \operatorname{GELU} \circ \operatorname{Conv}^{3}_{4 \to 32}$, shared by all blocks, and then applies a learned channel-wise scale $\boldsymbol{\sigma}_\ell \in \R^{d}$ and shift $\boldsymbol{\beta}_\ell \in \R^{d}$ of block $\ell$.
The second update is the self-attention across frames, which treats the $T_f$ frames of each latent voxel as a sequence without masking, so that a frame can depend on EEG from anywhere in the window.
The third update is the cross-attention to the EEG embedding, in which the $V$ voxels of frame $t$ attend to the $C$ electrode tokens $\mathbf{e}_t$ of the same frame.
Its output projection is initialized to zero, so that it contributes nothing at initialization.
The fourth update is the 3D convolution within each frame on the $18{\times}22{\times}18$ latent grid,
\begin{equation}
\operatorname{ConvBlock} = \operatorname{Conv}^{1}_{d \to d} \circ \operatorname{GN} \circ \operatorname{GELU} \circ \operatorname{Conv}^{3}_{d \to d} \circ \operatorname{Conv}^{1}_{d \to d} \circ \operatorname{GN} \circ \operatorname{GELU},
\label{eq:app_convblock}
\end{equation}
where $\operatorname{GN}$~\citep{wu2018group} is group normalization with $32$ groups and the $3{\times}3{\times}3$ convolution splits the channels into two groups.
As the blocks have no separate feed-forward layer, this convolution also serves that role.
\subsection{Low-Rank Spatiotemporal Offset}
\label{app:arch_offset}

The coefficient vector $\mathbf{c}$ of the offset $\mathbf{P}$ in Eq.~(\ref{eq:offset}) is predicted from the EEG embedding by attention pooling over all frames and electrodes of the window,
\begin{equation}
\mathbf{c} = \operatorname{FC}\Big(\operatorname{LN}\Big(\sum_{t=1}^{T_f}\sum_{j=1}^{C} \alpha_{t,j}\,\mathbf{e}_{t,j}\Big)\Big),
\qquad
\alpha_{t,j} = \frac{\exp\big(\mathbf{q}^{\top}\mathbf{e}_{t,j}/\sqrt{d}\big)}{\sum_{t'=1}^{T_f}\sum_{j'=1}^{C}\exp\big(\mathbf{q}^{\top}\mathbf{e}_{t',j'}/\sqrt{d}\big)},
\label{eq:app_offset_coef}
\end{equation}
where $\mathbf{q} \in \R^{d}$ is a learned query and $\operatorname{FC}$ maps from $d$ to $K$ channels.
A single $\mathbf{c}$ is thus predicted for the whole window.

The offset is then formed by weighting each of the $K$ learned components by its coefficient,
\begin{equation}
\mathbf{P} = \sum_{k=1}^{K} c_k\,\mathbf{b}^{\text{vol}}_k\big(\mathbf{b}^{\text{time}}_k\big)^{\top},
\qquad
P_{v,t} = \sum_{k=1}^{K} c_k\,B^{\text{vol}}_{v,k}\,B^{\text{time}}_{t,k},
\label{eq:app_offset}
\end{equation}
so that entry $(v,t)$ of $\mathbf{P}$ is the sum over components of the coefficient, the component's value at latent entry $v$, and its value at frame $t$.
Each volumetric component $\mathbf{b}^{\text{vol}}_k$ spans all $4$ channels of the $18{\times}22{\times}18$ latent grid, and each temporal component $\mathbf{b}^{\text{time}}_k$ is indexed by the position of a frame within the window, not within the film.
$\mathbf{P}$ is reshaped to $T_f{\times}4{\times}18{\times}22{\times}18$ and added to the output of the MLP in the latent space, before decoding with $\mathcal{D}$.

\section{Implementation Details}\label{app:impl}

\subsection{EEG Preprocessing}
\label{supp:details_eeg}

We cut the EEG recordings to the start and stop markers denoted by subject metadata, giving the $128$ recording channels and the Cz reference at $500$\,Hz.
The segment is re-referenced to the common average, which makes Cz an ordinary data channel, so the model sees $129$ channels.
It is then high-pass filtered at $0.3$\,Hz to remove slow drifts, notch filtered at $60$\,Hz to remove power-line interference, and resampled to $200$\,Hz with a polyphase anti-aliasing filter.
We clip amplitudes to $\pm500$\,$\mu$V when loaded, to suppress the electrode-pop artifacts common in pediatric recordings.
The $200$\,Hz rate matches the frozen REVE encoder~\citep{el2025reve}, which was pretrained on $200$\,Hz EEG.
Because REVE takes arbitrary montages, all $129$ channels are passed with their EGI electrode positions from REVE's released position bank, without channel selection or interpolation.

\subsection{MRI Preprocessing}
\label{supp:details_mri}

T1w and BOLD runs go through fMRIPrep~$25.2.3$~\citep{esteban2019fmriprep}.
Only its T1w-space outputs enter \benchmark, so no sMRI or fMRI volume is warped to a template.
fMRIPrep also estimates each subject's normalization to MNI152NLin2009cAsym, which we only use to warm the DiFuMo-64 atlas into native spaces.
Initial non-steady-state volumes keep their indices but are excluded from every window.
Each subject's grid is $72{\times}88{\times}72$ voxels at $2.4$\,mm, a $172.8{\times}211.2{\times}172.8$\,mm field of view centred on the brain centroid.
We resample volumes trilinearly onto it and normalize them to $[0,1]$ using the per-run minimum and maximum, which we store and reuse at evaluation.

The DiFuMo-64 atlas~\citep{dadi2020fine} is defined on the MNI152NLin6Asym template, so the atlas moves to the subject rather than the subject to the atlas.
We compose a transform from MNI152NLin6Asym with the inverse of the fMRI mapping to MNI152NLin2009cAsym, applying it per-subject to the DiFuMo-64 soft masks with linear interpolation, and clip them at zero.
The same maps pooled onto the latent grid define the ROI projection used in the training loss.
At $9.6$\,mm the latent grid is coarse relative to acquisition, but DiFuMo modes are smooth over centimetres, so their weighted means survive the pooling, and no decode step is needed per training window.

\subsection{Latent and ROI Projection}
\label{supp:details-proj}

We use the pre-trained MAISI autoencoder~\citep{guo2024maisi} without modifying its released weights.
MAISI is a MONAI-based KL autoencoder with three resolution levels ($64$, $128$, and $256$ channels), two GroupNorm--SiLU residual blocks per level, no attention, and nearest-neighbor upsampling paired with $3{\times}3{\times}3$ convolutions between stages.
Its two downsampling stages provide a $4\times$ spatial compression, mapping the $2.4$\,mm native grid ($72{\times}88{\times}72$) to a $4{\times}18{\times}22{\times}18$ latent representation.

When loading latents, we normalize to unit variance, and invert the normalization before decoding during prediction.
The ROI projection matrix in the loss is fitted exclusively on training runs, separately for each movie condition.
Specifically, for each of the $64$ modes, a ridge regression ($\lambda = 0.0001 \times \text{mean feature variance}$) maps the four latent channels pooled under that mode to the measured ROI signal, yielding a $64{\times}4$ weight matrix.
Single-film models never access the alternate film's fMRI, even for computing these projection statistics.

\begin{table}[t]
\centering
\caption{
Training configuration of the five models.
Architectures and inputs are described in Section~\ref{sec:exp}.
Unlisted UnEBOLT and E2fNet settings follow their released code, including UnEBOLT's per-run centering and scaling of each ROI target.
$r_t$ and $r_s$ denote the Pearson correlation between predicted and ground-truth ROI signals along time and across ROIs.
The batch size listed for Spec2VolCAMU-Net is the effective batch size.
}
\label{tab:training_config}
\resizebox{\linewidth}{!}{%
\setlength{\tabcolsep}{5pt}
\renewcommand{\arraystretch}{1.08}
\begin{tabular}{@{}llll@{}}
\toprule
& \textbf{\model} & \textbf{UnEBOLT} & \textbf{E2fNet} \\
\midrule
Backbone & width 128, depth 4, 8 heads & LaBraM-base, linear head & released encoder--decoder \\
Input per target & 96\,s EEG window, sMRI latent & trailing 16\,s EEG, 26 channels & spectrogram of trailing 16\,s EEG \\
Output & $4{\times}120{\times}18{\times}22{\times}18$ latent & 64 ROI signals per frame & one $72{\times}88{\times}72$ volume \\
Training samples & 120-frame windows, 4\,s stride & every eligible frame & every eligible frame \\
Loss & Eq.~(\ref{eq:loss}) & $0.8\,\mathrm{MSE}+0.1(1-r_t)+0.1(1-r_s)$ & $0.5\,\mathrm{MSE}+0.5\,\mathrm{SSIM\ loss}$ \\
Optimizer & AdamW & AdamW, layer-wise LR decay 0.65 & AdamW \\
Learning rate & 0.001 & 0.0003 & 0.001 \\
Weight decay & 0.01 & 0.05, none on bias/norm/tokens & 0.01 \\
Warm-up & none & 5 epochs & 50 updates \\
Schedule & cosine to 0 & cosine to 0.000001 & cosine, 5 restart cycles \\
Gradient clipping & norm 1.0 & none & norm 1.0 \\
Batch & 2 windows & within-run blocks of $\leq 64$ frames & 32 frames \\
Epochs & 20 & 40 & 50 \\
Validation Criteria & temporal $r$ & loss & SSIM \\
\midrule
& \textbf{NT-ViT} & \multicolumn{2}{l}{\textbf{Spec2VolCAMU-Net}} \\
\midrule
Backbone & ViT, 3 layers, width 256 & \multicolumn{2}{l}{CNN; Vision-Mamba U-Net} \\
Input per target & spectrogram of concurrent 0.8\,s EEG & \multicolumn{2}{l}{spectrogram of trailing 16\,s EEG} \\
Output & one whole-brain volume & \multicolumn{2}{l}{one $72{\times}88{\times}72$ volume} \\
Training samples & every frame & \multicolumn{2}{l}{every eligible frame} \\
Loss & MSE; domain matching enabled & \multicolumn{2}{l}{$0.5\,\mathrm{MSE}+0.5(1-\mathrm{SSIM}_{2D})$} \\
Optimizer & AdamW & \multicolumn{2}{l}{AdamW} \\
Learning rate & 0.0005 & \multicolumn{2}{l}{0.001} \\
Weight decay & 0.01 & \multicolumn{2}{l}{0.01} \\
Warm-up & none & \multicolumn{2}{l}{50 updates} \\
Schedule & none & \multicolumn{2}{l}{cosine with hard restarts} \\
Gradient clipping & norm 1.0 & \multicolumn{2}{l}{norm 1.0} \\
Batch & 128 frames & \multicolumn{2}{l}{32 frames (effective)} \\
Epochs & 30 & \multicolumn{2}{l}{50} \\
Validation Criteria & SSIM & \multicolumn{2}{l}{SSIM} \\
\bottomrule
\end{tabular}%
}
\end{table}

\subsection{Evaluation Protocol}
\label{supp:eval_protocol}
\model trains on windows starting every $5$ frames and keeps an exponential moving average (EMA) of its weights with decay $0.999$.
We report one of its $20$ epoch checkpoints with the highest temporal $r$ on the validation subjects.
At test time, its windows start every $5$ frames, each window is decoded onto the subject's $2.4$\,mm grid, and overlapping decoded volumes are averaged per frame.
UnEBOLT, E2fNet, NT-ViT, and Spec2VolCAMU-Net predict each frame directly as they are originally trained.
\model and NT-ViT are scored on frames $0$--$199$ (DM) and $0$--$239$ (TP), and other baselines skip the first 20 frames, as there is insufficient EEG context until frame 20.
Voxel metrics use the positive support of the subject's DiFuMo maps, and regional signals are DiFuMo-weighted means of the volumes.
FC is left undefined for a subject if any region lacks a valid prediction.
REVE's pretraining data include HBN EEG, and we did not audit participant overlap, so held-out refers to the fMRI targets and model selection.

\section{Results on Low-Motion Runs}\label{app:lowmotion}

Head motion is a well-documented confound in fMRI that can induce spurious temporal correlations and distort functional connectivity estimates.
To verify that model predictions reflect true neural dynamics rather than motion artifacts, we evaluate performance on the low-motion subset of test runs (mean framewise displacement $< 0.2$\,mm) in Table~\ref{tab:movie_results_lowmotion}.
For all models except Spec2VolCAMU-Net, filtering out high-motion runs substantially reduces functional connectivity error (FC MSE) on both films, with \model and UnEBOLT showing notable gains in temporal correlation.

\begin{table}[t!]
\centering
\caption{
Test performance on low-motion runs (mean FD $<0.2$\,mm), with $33$ (DM) and $30$ (TP) subjects.
$^\dagger$ UnEBOLT directly predicts the brain signals for each ROI so voxel-level metrics are not applicable.
}
\label{tab:movie_results_lowmotion}
\resizebox{\linewidth}{!}{%
\setlength{\tabcolsep}{2.5pt}
\renewcommand{\arraystretch}{1.15}
\begin{tabular}{@{}llrrrrrr@{}}
\toprule
\multirow{2}{*}{Movie} & \multirow{2}{*}{Model} & \multicolumn{3}{c}{Voxel-level} & \multicolumn{3}{c}{Region-level (DiFuMo-64)} \\
\cmidrule(lr){3-5} \cmidrule(lr){6-8}
& & MSE ($\times 10^{-3}$) $\downarrow$ & PSNR $\uparrow$ & SSIM $\uparrow$ & Temporal $r$ $\uparrow$ & FC $r$ $\uparrow$ & FC MSE $\downarrow$ \\
\midrule
\multirow{6}{*}{DM} & UnEBOLT & ---$^\dagger$ & --- & --- & $0.087 \pm 0.011$ & $0.250 \pm 0.037$ & $\mathbf{0.159 \pm 0.013}$ \\
& E2fNet & $13.71 \pm 0.57$ & $19.27 \pm 0.21$ & $0.620 \pm 0.011$ & $-0.029 \pm 0.019$ & $0.090 \pm 0.066$ & $0.201 \pm 0.051$ \\
& NT-ViT & $12.51 \pm 0.14$ & $19.63 \pm 0.04$ & $0.630 \pm 0.005$ & $0.056 \pm 0.021$ & $0.111 \pm 0.038$ & $0.228 \pm 0.004$ \\
& Spec2VolCAMU-Net & $12.81 \pm 0.15$ & $19.53 \pm 0.05$ & $0.650 \pm 0.001$ & $0.000 \pm 0.002$ & $0.134 \pm 0.005$ & $0.325 \pm 0.003$ \\
& \model{} w/o sMRI & $13.72 \pm 0.13$ & $19.33 \pm 0.04$ & $0.592 \pm 0.003$ & $0.397 \pm 0.014$ & $0.308 \pm 0.017$ & $0.220 \pm 0.036$ \\
& \model (ours) & $\mathbf{9.25 \pm 0.28}$ & $\mathbf{21.72 \pm 0.09}$ & $\mathbf{0.795 \pm 0.001}$ & $\mathbf{0.400 \pm 0.010}$ & $\mathbf{0.365 \pm 0.008}$ & $0.165 \pm 0.010$ \\
\midrule
\multirow{6}{*}{TP} & UnEBOLT & ---$^\dagger$ & --- & --- & $0.111 \pm 0.020$ & $0.329 \pm 0.023$ & $0.178 \pm 0.023$ \\
& E2fNet & $12.33 \pm 0.85$ & $19.54 \pm 0.28$ & $0.606 \pm 0.021$ & $-0.003 \pm 0.012$ & $0.121 \pm 0.063$ & $0.184 \pm 0.045$ \\
& NT-ViT & $11.40 \pm 0.38$ & $19.84 \pm 0.15$ & $0.613 \pm 0.001$ & $0.021 \pm 0.013$ & $0.047 \pm 0.041$ & $0.224 \pm 0.000$ \\
& Spec2VolCAMU-Net & $11.32 \pm 0.06$ & $19.92 \pm 0.04$ & $0.631 \pm 0.001$ & $0.000 \pm 0.002$ & $0.145 \pm 0.004$ & $0.285 \pm 0.003$ \\
& \model{} w/o sMRI & $12.61 \pm 0.22$ & $19.72 \pm 0.06$ & $0.581 \pm 0.004$ & $0.428 \pm 0.012$ & $0.286 \pm 0.014$ & $0.183 \pm 0.015$ \\
& \model (ours) & $\mathbf{7.75 \pm 0.21}$ & $\mathbf{22.60 \pm 0.06}$ & $\mathbf{0.776 \pm 0.001}$ & $\mathbf{0.438 \pm 0.012}$ & $\mathbf{0.341 \pm 0.015}$ & $\mathbf{0.154 \pm 0.007}$ \\
\bottomrule
\end{tabular}%
}

\end{table}
\section{Ablation Study}

\subsection{Training Objectives}
\label{supp:loss}
We ablate the regional correlation loss $\mathcal{L}_{\mathrm{corr}}$, retaining the latent reconstruction loss $\mathcal{L}_{\mathrm{mse}}$ in both variants.
As shown in Table~\ref{tab:loss}, reconstruction alone produces low mean temporal correlations ($0.057$ on DM and $0.053$ on TP), despite competitive voxel-level scores.
Adding $\mathcal{L}_{\mathrm{corr}}$ increases temporal correlation to $0.332$ and $0.307$, respectively, and improves both FC correlation and FC MSE on both films.
These results demonstrate the importance of explicitly supervising regional dynamics alongside reconstruction.

\begin{table}[t!]
\centering
\caption{
Training-objective ablations on DM and TP.
Both variants retain the latent reconstruction loss $\mathcal{L}_{\mathrm{mse}}$.
Best mean results per movie and metric are bold.
}
\label{tab:loss}
\resizebox{\linewidth}{!}{%
\setlength{\tabcolsep}{2.5pt}
\renewcommand{\arraystretch}{1.15}
\begin{tabular}{@{}lccrrrrrr@{}}
\toprule
\multirow{2}{*}{Movie} & \multirow{2}{*}{$\mathcal{L}_{\mathrm{mse}}$} & \multirow{2}{*}{$\mathcal{L}_{\mathrm{corr}}$} & \multicolumn{3}{c}{Voxel-level} & \multicolumn{3}{c}{Region-level (DiFuMo-64)} \\
\cmidrule(lr){4-6} \cmidrule(lr){7-9}
& & & MSE ($\times 10^{-3}$) $\downarrow$ & PSNR $\uparrow$ & SSIM $\uparrow$ & Temporal $r$ $\uparrow$ & FC $r$ $\uparrow$ & FC MSE $\downarrow$ \\
\midrule
\multirow{2}{*}{DM} & $\checkmark$ & & $\mathbf{7.79 \pm 0.57}$ & $\mathbf{22.47 \pm 0.29}$ & $\mathbf{0.810 \pm 0.014}$ & $0.057 \pm 0.052$ & $0.129 \pm 0.041$ & $0.243 \pm 0.018$ \\
& $\checkmark$ & $\checkmark$ & $8.02 \pm 0.18$ & $22.31 \pm 0.07$ & $0.805 \pm 0.001$ & $\mathbf{0.332 \pm 0.005}$ & $\mathbf{0.305 \pm 0.013}$ & $\mathbf{0.215 \pm 0.010}$ \\
\midrule
\multirow{2}{*}{TP} & $\checkmark$ & & $8.36 \pm 1.68$ & $22.06 \pm 0.93$ & $0.755 \pm 0.069$ & $0.053 \pm 0.086$ & $0.131 \pm 0.047$ & $0.253 \pm 0.035$ \\
& $\checkmark$ & $\checkmark$ & $\mathbf{7.59 \pm 0.04}$ & $\mathbf{22.46 \pm 0.04}$ & $\mathbf{0.786 \pm 0.001}$ & $\mathbf{0.307 \pm 0.006}$ & $\mathbf{0.214 \pm 0.003}$ & $\mathbf{0.212 \pm 0.005}$ \\
\bottomrule
\end{tabular}%
}
\end{table}

\subsection{EEG encoder}
\label{app:eeg_controls}

On \emph{Despicable Me}, we evaluate UnEBOLT with REVE and 129 EEG channels.
As shown in Table~\ref{tab:eeg_controls}, these changes do not consistently improve UnEBOLT's performance over its original configuration.
With the same frozen REVE encoder, 129 channels, and 16\,s context, \model achieves higher temporal and FC correlations. Extending \model's context to 96\,s further improves temporal correlation.

\begin{table}[t!]
\centering
\caption{
EEG encoder, channel-count, and context controls on DM.
Original UnEBOLT fine-tunes LaBraM.
We evaluate UnEBOLT with REVE encoder using 129 channels, and \model with shorter context length.
}
\label{tab:eeg_controls}
\resizebox{\linewidth}{!}{%
\setlength{\tabcolsep}{3pt}
\renewcommand{\arraystretch}{1.15}
\begin{tabular}{@{}lrlrrrr@{}}
\toprule
Model & Context (s) & EEG encoder & Channels & Temporal $r$ $\uparrow$ & FC $r$ $\uparrow$ & FC MSE $\downarrow$ \\
\midrule
UnEBOLT (original) & 16 & LaBraM & 26 & $0.065 \pm 0.005$ & $0.154 \pm 0.032$ & $0.216 \pm 0.019$ \\
UnEBOLT & 16 & REVE & 129 & $0.077 \pm 0.006$ & $0.219 \pm 0.038$ & $0.224 \pm 0.013$ \\
\model & 16 & REVE & 129 & $0.123 \pm 0.022$ & $0.302 \pm 0.005$ & $\mathbf{0.203 \pm 0.010}$ \\
\model (ours) & 96 & REVE & 129 & $\mathbf{0.332 \pm 0.005}$ & $\mathbf{0.305 \pm 0.013}$ & $0.215 \pm 0.010$ \\
\bottomrule
\end{tabular}
}
\end{table}

\section{Cross-Movie Transfer Across Models}
\label{app:cross_movie}

We evaluate all six models on the alternate movie without any fine-tuning, selecting checkpoints using the training film validation set. Table~\ref{tab:cross_movie_results} reports both transfer directions.
\model achieves the highest mean temporal correlation and the best voxel-level reconstruction in both transfer directions.
FC correlation favors \model for TP$\to$DM and its template-input variant for DM$\to$TP, while FC MSE favors E2fNet and UnEBOLT, respectively.

\begin{table}[t!]
\centering
\caption{
Cross-movie test performance of UnEBOLT~\citep{li2026unebolt}, E2fNet~\citep{roos2025e2fnet}, NT-ViT, Spec2VolCAMU-Net, and \model.
Bold denotes the best mean within each transfer direction.
$^\dagger$ UnEBOLT predicts ROI signals only so voxel-level metrics are not applicable. \model w/o sMRI receives the MNI152 template in place of the subject’s sMRI.
}
\label{tab:cross_movie_results}
\resizebox{\linewidth}{!}{%
\setlength{\tabcolsep}{2.5pt}
\renewcommand{\arraystretch}{1.15}
\begin{tabular}{@{}llrrrrrr@{}}
\toprule
\multirow{2}{*}{Train$\to$Test} & \multirow{2}{*}{Model} & \multicolumn{3}{c}{Voxel-level} & \multicolumn{3}{c}{Region-level (DiFuMo-64)} \\
\cmidrule(lr){3-5} \cmidrule(lr){6-8}
& & MSE ($\times 10^{-3}$) $\downarrow$ & PSNR $\uparrow$ & SSIM $\uparrow$ & Temporal $r$ $\uparrow$ & FC $r$ $\uparrow$ & FC MSE $\downarrow$ \\
\midrule
\multirow{6}{*}{TP$\to$DM} & UnEBOLT & ---$^\dagger$ & --- & --- & $0.037 \pm 0.012$ & $0.197 \pm 0.015$ & $0.232 \pm 0.025$ \\
& E2fNet & $12.72 \pm 0.92$ & $19.72 \pm 0.35$ & $0.644 \pm 0.020$ & $-0.003 \pm 0.020$ & $0.123 \pm 0.067$ & $\mathbf{0.231 \pm 0.051}$ \\
& NT-ViT & $11.66 \pm 0.42$ & $20.22 \pm 0.11$ & $0.661 \pm 0.001$ & $0.005 \pm 0.009$ & $0.061 \pm 0.033$ & $0.320 \pm 0.000$ \\
& Spec2VolCAMU-Net & $11.45 \pm 0.08$ & $20.20 \pm 0.02$ & $0.678 \pm 0.000$ & $0.001 \pm 0.002$ & $0.123 \pm 0.004$ & $0.300 \pm 0.003$ \\
& \model{} w/o sMRI & $12.28 \pm 0.17$ & $19.89 \pm 0.05$ & $0.632 \pm 0.003$ & $0.287 \pm 0.010$ & $0.289 \pm 0.015$ & $0.251 \pm 0.010$ \\
& \model (ours) & $\mathbf{8.58 \pm 0.16}$ & $\mathbf{21.99 \pm 0.08}$ & $\mathbf{0.800 \pm 0.001}$ & $\mathbf{0.292 \pm 0.009}$ & $\mathbf{0.294 \pm 0.008}$ & $0.234 \pm 0.005$ \\
\midrule
\multirow{6}{*}{DM$\to$TP} & UnEBOLT & ---$^\dagger$ & --- & --- & $0.036 \pm 0.012$ & $0.099 \pm 0.026$ & $\mathbf{0.234 \pm 0.014}$ \\
& E2fNet & $13.71 \pm 0.79$ & $19.55 \pm 0.28$ & $0.635 \pm 0.009$ & $0.000 \pm 0.015$ & $0.131 \pm 0.058$ & $0.265 \pm 0.067$ \\
& NT-ViT & $13.24 \pm 0.44$ & $19.79 \pm 0.12$ & $0.646 \pm 0.005$ & $0.049 \pm 0.021$ & $0.144 \pm 0.038$ & $0.316 \pm 0.004$ \\
& Spec2VolCAMU-Net & $13.08 \pm 0.45$ & $19.80 \pm 0.13$ & $0.663 \pm 0.001$ & $-0.001 \pm 0.001$ & $0.125 \pm 0.003$ & $0.297 \pm 0.002$ \\
& \model{} w/o sMRI & $11.65 \pm 0.14$ & $20.14 \pm 0.05$ & $0.622 \pm 0.002$ & $0.284 \pm 0.009$ & $\mathbf{0.197 \pm 0.015}$ & $0.259 \pm 0.022$ \\
& \model (ours) & $\mathbf{7.60 \pm 0.06}$ & $\mathbf{22.46 \pm 0.03}$ & $\mathbf{0.789 \pm 0.001}$ & $\mathbf{0.289 \pm 0.007}$ & $0.184 \pm 0.016$ & $0.254 \pm 0.011$ \\
\bottomrule
\end{tabular}
}
\end{table}

\end{document}